\RequirePackage{fix-cm}
\documentclass[fleqn,usenatbib]{mnras}

\usepackage{newtxtext,newtxmath}
\usepackage[T1]{fontenc}

\DeclareRobustCommand{\VAN}[3]{#2}
\let\VANthebibliography\thebibliography
\def\thebibliography{\DeclareRobustCommand{\VAN}[3]{##3}\VANthebibliography}

\usepackage{graphicx}	% Including figure files
\usepackage{amsmath}	% Advanced maths commands

\title[A NIRISS view of stellar populations in GCs]{Globular Clusters in the Times of the JWST. III. NIRISS data plus $\omega$\,Centauri: new insights into stellar populations}

\author[V. Altomonte et al.]{V. Altomonte$^{1}$,
A. P. Milone$^{1,2}$, 
P. Benotto$^{1,2}$, 
A. F. Marino$^{2}$, 
G. Cordoni$^{3}$,\thanks{E-mail: giacomo.cordoni@anu.edu.au} 
M. V. Legnardi$^{1}$, 
\newauthor
E. Dondoglio$^{4}$, 
F. Muratore$^{1}$,
T. Ziliotto$^{5}$,
Y. Cavecchi$^{6,7}$,
F. D'Antona$^{8}$,
L. N. Gorza$^{9}$,
S. Jang$^{10}$,
\newauthor
A. Mastrobuono-Battisti$^{1,2,11}$,
J. Qi$^{1}$,
A. Renzini$^{2}$,
K. Shah$^{1}$, 
H. Stinshoff$^{9}$,
D. Sz\'ecsi$^{9}$,
\newauthor
C. Ventura$^{8}$,
P. Ventura$^{8}$,
and B. Vulcani$^{2}$ %(et al.?)
\\
\\
$^{1}$ Dipartimento di Fisica e Astronomia ``Galileo Galilei'', Università di Padova, Vicolo dell'Osservatorio 3, 35122 Padova, Italy \\
$^{2}$ Istituto Nazionale di Astrofisica - Osservatorio Astronomico di Padova, Vicolo dell'Osservatorio 5, 35122 Padova, Italy \\
$^{3}$ Research School of Astronomy \& Astrophysics, Australian National University, Canberra, ACT 2611, Australia \\
$^{4}$ Physics Department, American University of  Sharjah, P.O. Box 26666, Sharjah, UAE \\
$^{5}$ Space Telescope Science Institute, 3700 San Martin Drive, Baltimore, MD 21218, USA \\
$^{6}$ Departamento de Astrofisica, Universidad de La Laguna, 38206, San Cristobal de La Laguna, Tenerife, Spain \\
$^{7}$  Instituto de Astrofísica de Canarias, E-38205 San Cristóbal de La Laguna, Tenerife, Spain \\
$^{8}$ Istituto Nazionale di Astrofisica, Osservatorio Astronomico di Roma, Via Frascati 33, 00077 Monte Porzio Catone, Italy \\
$^{9}$ Institute of Astronomy, Faculty of Physics, Astronomy and Informatics, Nicolaus Copernicus University, Grudziądzka 5, 87-100 Toruń, Poland \\
$^{10}$ Center for Galaxy Evolution Research and Department of Astronomy, Yonsei University, Seoul 03722, Republic of Korea \\
$^{11}$ Dipartimento di Tecnica e Gestione dei Sistemi Industriali, Universit\'a degli Studi di Padova, Stradella S. Nicola 3, I-36100 Vicenza, Italy \\
}

\date{Accepted XXX. Received YYY; in original form ZZZ}

\pubyear{2026}

\begin{document}
\label{firstpage}
\pagerange{\pageref{firstpage}--\pageref{lastpage}}
\maketitle

\begin{abstract}
Globular clusters (GCs) are complex systems whose stellar populations trace their formation and evolution. Studying their properties across stellar masses sheds light on the physical processes shaping them.
We present new observations of six Galactic GCs (NGC\,288, NGC\,1851, NGC\,2808, NGC\,6553, NGC\,6656, and NGC\,6723) obtained with the Near Infrared Imager and Slitless Spectrograph (NIRISS) aboard the James Webb Space Telescope (JWST) as part of the JWST GCs survey GO-8960, combined with archival NIRCam and NIRISS data for $\omega$\,Centauri. Colour-magnitude diagrams reveal multiple-population (MP) signatures down to $\sim 0.1\,M_\odot$. Alongside presenting this dataset, we highlight some scientific results. Incorporating Paper I NIRCam photometry, we investigate F115W-F200W colour sensitivity to chemical variations and quantify the MS broadening above and below the MS knee, tracing internal helium and oxygen spreads, respectively. Both broadenings correlate positively with present-day and initial cluster mass, corroborating that MP complexity increases with GC mass, while lower-MS broadening correlates with spectroscopic oxygen spreads as an effective photometric tracer. Substantial scatter among metal-rich bulge clusters suggests environmental effects, whereas Terzan 5's old populations follow classical GC mass-dependent trends, indicating similar MP formation mechanisms. In $\omega$\,Centauri, we identify the Jao gap along the main sequence (MS) and find that central fast-moving stars belong to both helium-rich and helium-poor populations. Finally, in NGC\,2808, all three second-population (2P) groups are more centrally concentrated than first-population (1P) stars. We provide the first radial distribution of the chemically intermediate, `Syrphid-like' 2P$_{\rm A}$ population, which shares the mildly anisotropic kinematics of 1P stars despite its central concentration.
\end{abstract}

\begin{keywords}
globular clusters: general -- stars: population II -- stars: abundances -- techniques: photometry
\end{keywords}

%%%%%%%%%%%%%%%%%%%%%%%%%%%%%%%%%%%%%%%%%%%%%%%%%%

%%%%%%%%%%%%%%%%% BODY OF PAPER %%%%%%%%%%%%%%%%%%

\section{Introduction}
Globular clusters (GCs) are among the oldest stellar systems in the Universe and represent fundamental laboratories for studying stellar evolution and internal cluster dynamics. While once regarded as prototype of simple stellar populations, it is now well known that the majority of GCs host multiple stellar populations (MPs) with distinct light-element abundances that manifest as a split or broadening of sequences in the colour-magnitude diagram \citep[CMD, see][for reviews]{kraft1994a, gratton2012a, milone2022a}. 
Despite extensive photometric studies largely driven by the \emph{Hubble Space Telescope} (HST) and ground-based telescopes, MPs in the very low-mass regime below the main-sequence (MS) knee have remained poorly explored due to observational limitations. In this context, the {\it James Webb Space Telescope} (JWST) has opened a new window onto the faintest stellar components of GCs, enabling high-precision photometry and astrometry down to the hydrogen-burning limit and beyond \citep[][]{marino2024a}.

This paper is the third contribution in a series dedicated to a homogeneous JWST survey of GCs. The survey is based primarily on deep observations obtained through JWST General Observer program GO-8960, complemented by archival JWST and HST data, and targets clusters spanning a broad range of metallicity, mass, and Galactic environment.
The observations are specifically designed to investigate the MPs phenomenon and for characterising the properties and origin of multiple stellar populations and for investigating their role in the formation and evolution of GCs, as well as their contribution to the assembly of the early Milky Way.

\begin{figure*}
    \centering
    \includegraphics[width=1\linewidth]{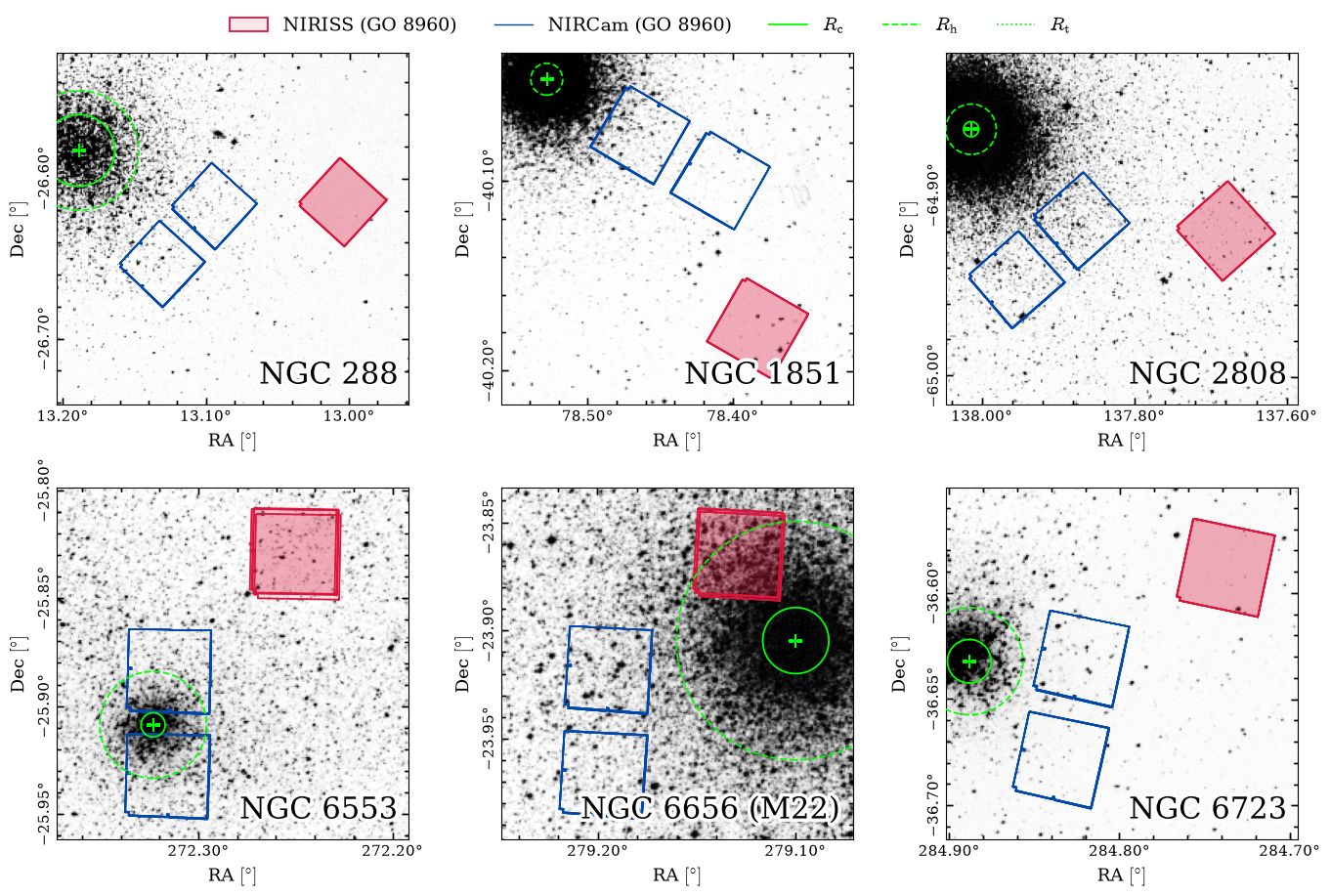}
    \caption{JWST fields of view for NIRISS (red shaded squares) and NIRCam (blue open squares) from the program GO-8960 overlaid on the six targeted GCs: NGC\,288, NGC\,1851, NGC\,2808, NGC\,6553, NGC\,6656 (M22), and NGC\,6723. The green cross marks the centre of each cluster, while the green circles indicate the core radius ($R_{\rm c}$, solid line), the half-light radius ($R_{\rm h}$, dashed line), and the tidal radius ($R_{\rm t}$, dotted line, which lies outside the displayed footprint). All these parameters are listed in \citet{baumgardt2018a}.}
    \label{fig:footprint_GO8960}
\end{figure*}

\begin{figure}
    \includegraphics[height=0.6\linewidth]{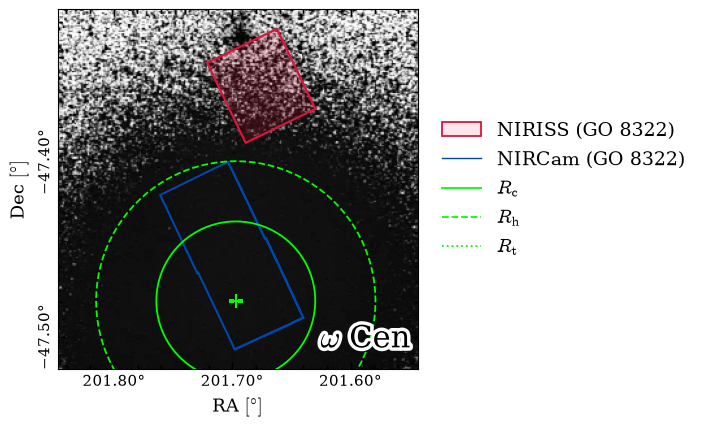}
    \caption{Same as Fig. \ref{fig:footprint_GO8960}, but for $\omega$ Centauri, observed under program GO-8322, showing the NIRISS (red shaded square) and NIRCam (blue open squares) fields of view.}
    \label{fig:footprint_omega}
\end{figure} 

The dataset also enables investigations of stellar evolution and the dynamical evolution of GCs, including the stellar mass function down to the very low-mass regime, the newly identified M-dwarf gap \citep{jao2018a, marchuk2026a}, and the metallicity distribution of first-population stars \citep{legnardi2022a, legnardi2024a}. Furthermore, it provides constraints on binary properties and internal kinematics, and allows studies of Galactic bulge stars along the clusters' line-of-sight.

The first paper of the series \citep[Paper I]{milone2026a} presented the survey design, data reduction procedures, and the first scientific results based on Near-Infrared Camera (NIRCam) imaging, whereas the second paper is focused on the internal dynamics of NGC\,2808 and on a `Syrphid-like' group of second-population stars, which mimic the kinematics of the first population \citep[Paper II]{Cordoni2026a}.

The present paper focuses on parallel photometric observations obtained with the Near Infrared Imager and Slitless Spectrograph (NIRISS) for NGC\,288, NGC\,1851, NGC\,2808, NGC\,6553, NGC\,6656, and NGC\,6723, as well as NIRISS and NIRCam archival observations of $\omega$\,Centauri. By combining the results presented here with those of Paper\,I (including the bulge stellar system Terzan 5), we further investigate the main properties of MPs in the clusters under study.

The paper is organised as follows. In Section\,\ref{sec:data}, we describe the observations, data reduction, and photometric calibration of the NIRISS and NIRCam imaging obtained through the F115W and F200W filters for the survey clusters, and present the resulting photometric catalogues. From the theoretical point of view, we also investigate how differences in chemical composition among multiple stellar populations affect their locations in CMDs constructed using NIRISS filters. Section\,\ref{sec:CMDs} presents the photometric diagrams obtained from the dataset analysed in this work. In Section \,\ref{sec:MSwidth}, we combine the data presented here with those from Paper\,I to investigate the relationships between the MS widths measured above and below the MS knee and cluster properties, leveraging their sensitivity to internal helium and oxygen variations to probe the mechanisms driving multiple populations. In Section \ref{sec:wCen}, we examine additional stellar features in $\omega$ Centauri, specifically exploring the population membership of central fast-moving stars and identifying the Jao gap along the lower MS. In Section \ref{sec:RD}, we examine the radial profile of the different stellar populations in NGC\,2808, focusing on the spatial distribution of the `Syrphid-like' population introduced in Paper II. Finally, Section \ref{sec:conclusions} summarises our results and discusses their implications.

\section{The data}\label{sec:data}

This section describes the dataset used in this work. While Paper~I focuses on the NIRCam database, here we concentrate primarily on the parallel NIRISS observations acquired through the F115W and F200W filters, which are similar to the corresponding NIRCam filters used in Paper I.

Our sample includes observations from GO-8960 (PI: A. P. Milone, A. F. Marino) of fields located in the direction of, or in the vicinity of, the GCs studied in Paper~I, namely NGC\,288, NGC\,1851, NGC\,2808, NGC\,6553, NGC\,6656, and NGC\,6723. We have also extended the survey to $\omega$\,Centauri by including NIRCam observations from GO-8322 (PI: M. H\"aberle) of its central field in the F115W and F200W short-wavelength filters, matching those used for the other GCs in Paper~I, as well as parallel NIRISS observations in the same filters targeting a more external field.

Because NIRISS operates in coordinated parallel mode during the primary NIRCam exposures, the two instruments simultaneously map two distinct fields separated by the fixed focal-plane offset of JWST. The spatial footprints of the GO\,8960 and GO\,8322 datasets are shown in Figures\,\ref{fig:footprint_GO8960} and \ref{fig:footprint_omega}, respectively. The main observational details, including the number of exposures and total exposure times, are summarised in Table~\ref{tab:obs_info}.

For NGC\,288, NGC\,1851, NGC\,2808, NGC\,6553, and NGC\,6723, the NIRISS fields probe regions farther from the cluster centres than the corresponding primary fields, providing an opportunity to investigate the faint stellar populations in the outer regions of these clusters. Because the peripheral fields are less crowded by GC members, they also reveal a large number of background extended objects. We describe their detection and release the corresponding extragalactic source catalogue in Appendix \ref{app:galaxies_background}. Conversely, for NGC\,6656, the NIRISS observations sample a region closer to the cluster centre than that covered by the primary dataset.

\renewcommand{\arraystretch}{1.5}
\begin{table*}
    \caption{Summary of the JWST data introduced in this work. For each cluster, we list the camera, the filters used, the number of images and the exposure time for each observation in each filter, and the observation date. The data of all clusters are collected as part of the observing program GO-8960  (Principal Investigators, PIs, A. P. Milone, and A. F. Marino), except for $\omega$\,Centauri for which we used data from GO-8322 (PI M. H\"aberle).}
    \centering
    \begin{tabular}{cccccc}
    \hline
    \hline
            ID & Camera & Filters & N $\times$ Exposure time [s] & Date &  \\
    \hline
    \hline
            NGC\,288  & NIRISS & F115W & 12$\times$268 & Nov 17 2025 & \\
                      & NIRISS & F200W & 12$\times$225 & Nov 17 2025 & \\
            NGC\,1851 & NIRISS & F115W & 12$\times$311 & Nov 14 2025 &\\
                      & NIRISS & F200W & 12$\times$225 & Nov 14 2025 & \\
            NGC\,2808 & NIRISS & F115W & 12$\times$354 & Mar 19-21 2026 & \\
                      & NIRISS & F200W & 12$\times$258 & Mar 19-21 2026 & \\
NGC\,6553 & NIRISS & F115W & 12$\times$354 & Sep 16-18 2025 & \\
          & NIRISS & F200W & 12$\times$268 & Sep 16-18 2025 & \\
NGC\,6656 & NIRISS & F115W & 12$\times$139 & Sep 20-25 2025 & \\
          & NIRISS & F200W & 12$\times$96  & Sep 20-25 2025 & \\
NGC\,6723 & NIRISS & F115W & 12$\times$268 & Sep 04 2025 & \\
          & NIRISS & F200W & 12$\times$225 & Sep 04 2025 & \\
$\omega$ Centauri & NIRISS & F115W & 4$\times$343 & July 30 2025 & \\
                  & NIRISS & F200W & 4$\times$343 & July 30 2025 & \\
                  & NIRCam & F115W & 4$\times$407 & July 30 2025 & \\
                  & NIRCam & F200W & 4$\times$407 & July 30 2025 & \\
    \hline
    \end{tabular}
    \vspace{0.5cm}
    \label{tab:obs_info}
\end{table*}

\subsection{Data Reduction}

To derive stellar magnitudes and positions for sources in the NIRISS and NIRCam images of this paper, we adopted a procedure similar to that described in Paper I, based on software developed by J.\,Anderson.
We first reduced the calibrated NIRISS exposures by using the \texttt{jwst1pass} software \citep{anderson2022a,libralato2023a}, a one-pass source-detection and PSF-fitting package optimised for undersampled JWST images. The software identifies point sources in individual, geometrically undistorted exposures and measures their positions and fluxes by fitting spatially variable empirical point spread functions (ePSFs), while accounting for the instrument's geometric distortion. For each exposure, the ePSF was constructed by perturbing the library PSF using bright, isolated, unsaturated stars in the field. The resulting source catalogues were then transformed onto a common astrometric reference frame tied to the \textit{Gaia} DR3 reference system.
For the calibrated NIRCam images, we followed a similar approach to obtain first-pass photometry and astrometry, using the \texttt{img2psf} and \texttt{img2xym} software packages \citep{anderson2000a,anderson2006a} to construct the ePSF and fit it to the detected sources.

The second-pass photometric and astrometric measurements were obtained with the \texttt{KS2} software package, developed by J. Anderson as an evolution of the \texttt{kitchen\_sync} program originally designed for the reduction of ACS/WFC images \citep{anderson2008a} and subsequently extended to other HST and JWST instruments \citep[e.g.,][]{sabbi2016a,bellini2017a,milone2023a}. We followed the reduction strategy described in Paper~I \citep{milone2026a}. \texttt{KS2} simultaneously analyses all available exposures, combining the information from individual images to optimise source detection and the measurement of stellar positions and fluxes over a wide dynamic range.

\begin{figure*}
    \centering
    \includegraphics[width=.39\linewidth]{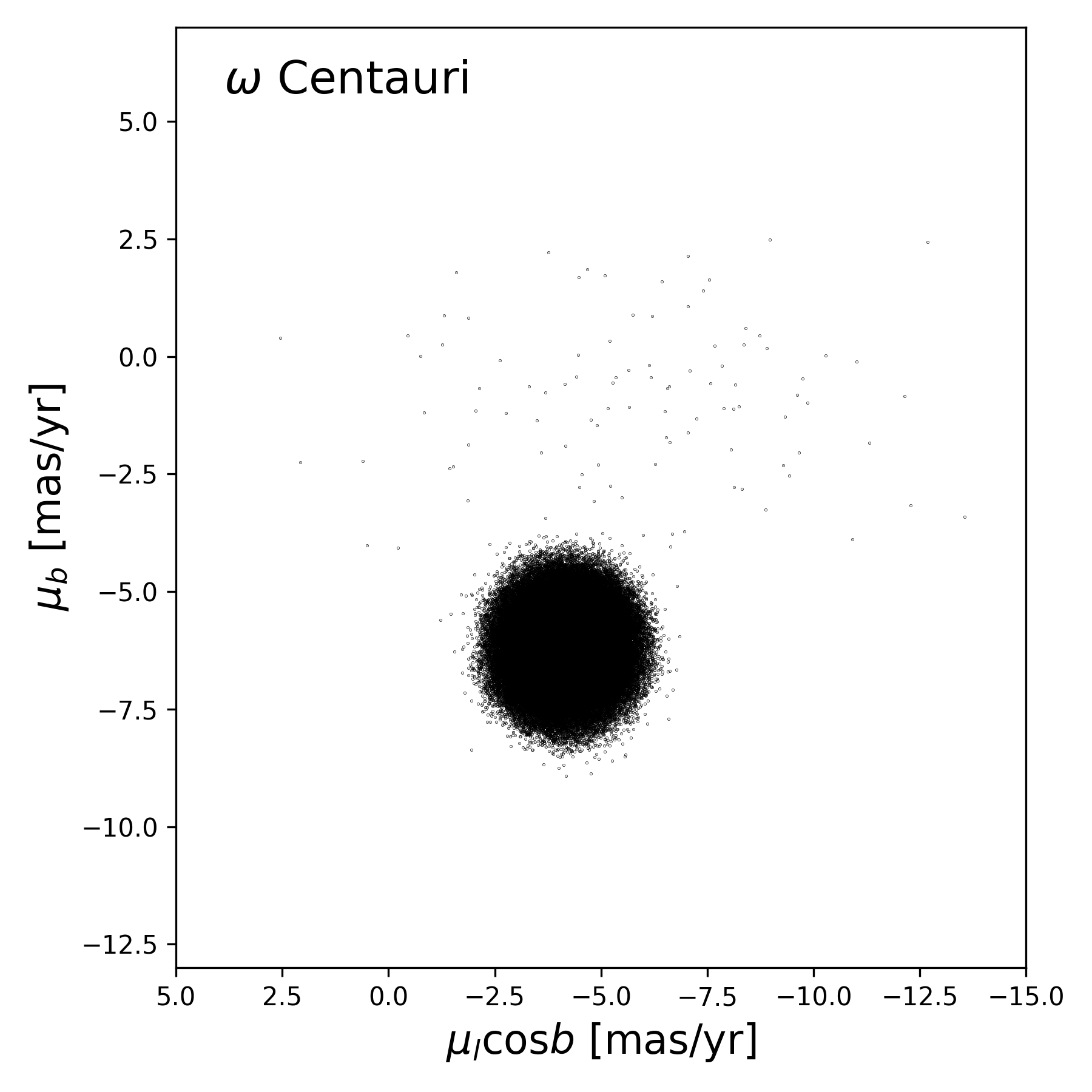} \includegraphics[width=.39    \linewidth]{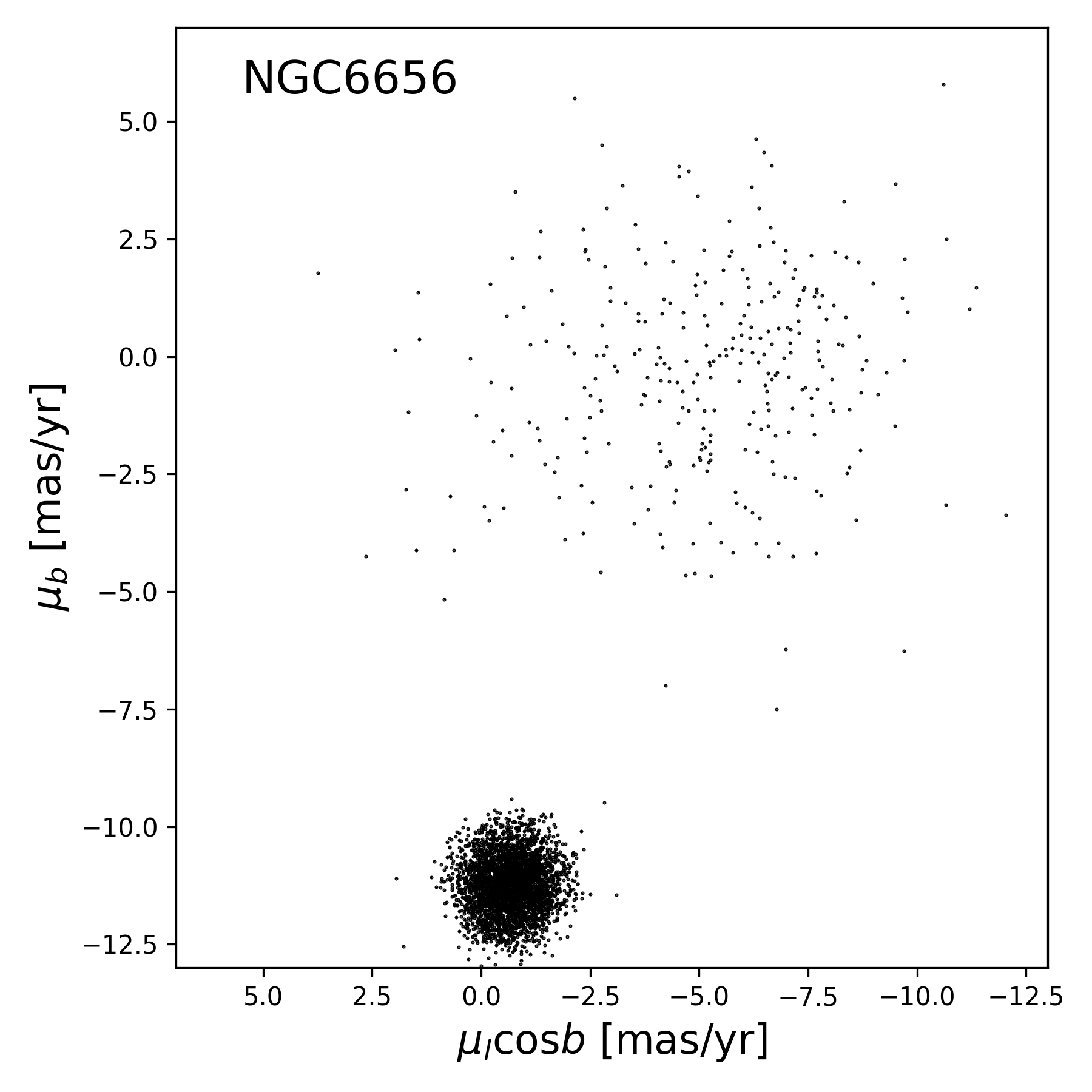}
    \caption{Proper motion diagrams of stars in the field of view of $\omega$ Centauri (left) and NGC\,6656 (right).}
    \label{fig:PMs}
\end{figure*}

For sources with sufficiently high signal-to-noise ratios, stellar positions and fluxes were determined independently in each exposure through ePSF fitting, and the final measurements were obtained by combining the individual results. Fainter sources were instead measured from neighbour-subtracted images using weighted-aperture photometry, a procedure specifically designed to maximise the recovery of low signal-to-noise stars in crowded fields. 

The quality of the measurements was assessed using the diagnostic parameters provided by \texttt{KS2}, including the quality of the PSF fit (\texttt{q}), the source-shape parameter (\texttt{RADXS}), and the scatter among repeated measurements. These diagnostics were used to reject poorly measured sources, non-stellar sources, and objects affected by crowding, following the selection criteria adopted in Paper~I.
Instrumental magnitudes were corrected for pixel-area variations and calibrated onto the Vega magnitude system using the latest STScI zero points and encircled-energy corrections\footnote{Information on the filters and their photometric calibration is available in the official JWST documentation for \href{https://jwst-docs.stsci.edu/jwst-near-infrared-imager-and-slitless-spectrograph/niriss-instrumentation/niriss-filters}{NIRISS} and \href{https://jwst-docs.stsci.edu/jwst-near-infrared-camera/nircam-performance/nircam-absolute-flux-calibration-and-zeropoints}{NIRCam}.}. 

For NGC\,2808, NGC\,6656, and $\omega$\,Centauri, we corrected the photometry for differential reddening following the procedure described by \cite{milone2012b}. The clusters NGC\,288 and NGC\,1851 experience relatively low levels of reddening \citep{legnardi2023a}. For these systems, we did not apply a differential-reddening correction after we verified that it did not significantly improve the photometry, owing to the limited number of cluster stars available to constrain the spatial variations in reddening. Finally, we did not correct the photometry of stars in the NGC\,6553 and NGC\,6723 fields, as the NIRISS field of view covers the outskirts of the clusters, where field stars predominate, limiting our ability to reliably characterise and correct differential reddening. 

For the central, NIRCam field of $\omega$\,Centauri and for  NGC\,6656, for which multi-epoch {\it HST} and {\it JWST} imaging is available\footnote{$\omega$ Centauri: \url{https://doi.org/10.17909/zgam-zn77} \\
NGC\,6656: \url{https://doi.org/10.17909/zds0-fx67}}, we measured the stellar proper motions shown in Figure\;\ref{fig:PMs}, following the same procedures adopted in Paper\,I, which are based on methods widely used in the literature \citep[e.g.,][]{anderson2003a, piotto2012a, bellini2014a, milone2023a}.

\subsection{Multiple populations in GCs from NIRISS photometry}\label{subsec:MPsNIRISS}

\begin{figure*}
    \centering
    \begin{minipage}[h]{0.65\textwidth} 
        \includegraphics[width=0.9\linewidth]{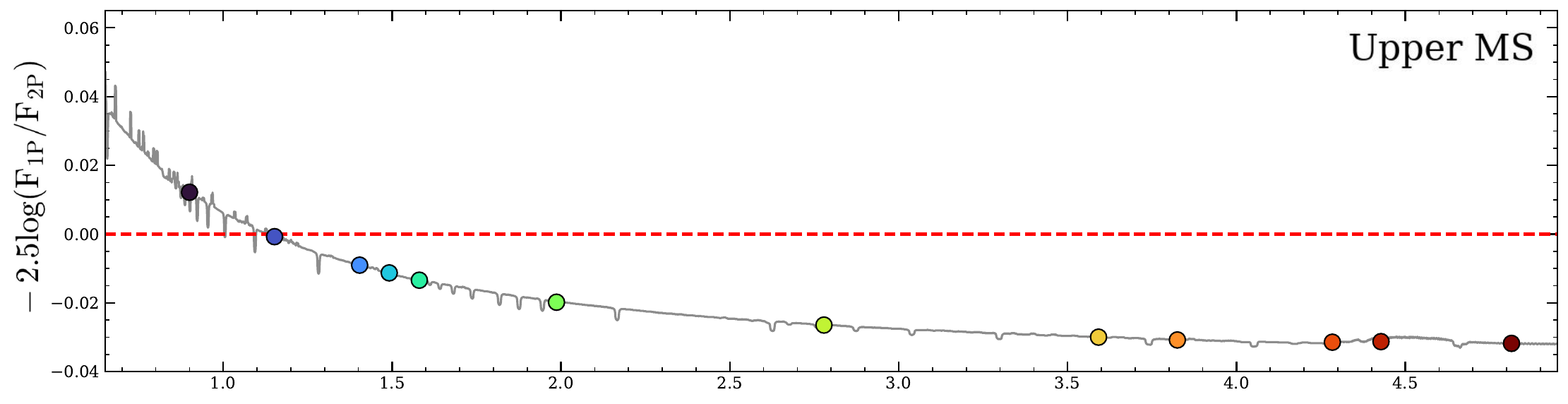} 
        \vspace{0.1cm} 
        \includegraphics[width=\linewidth]{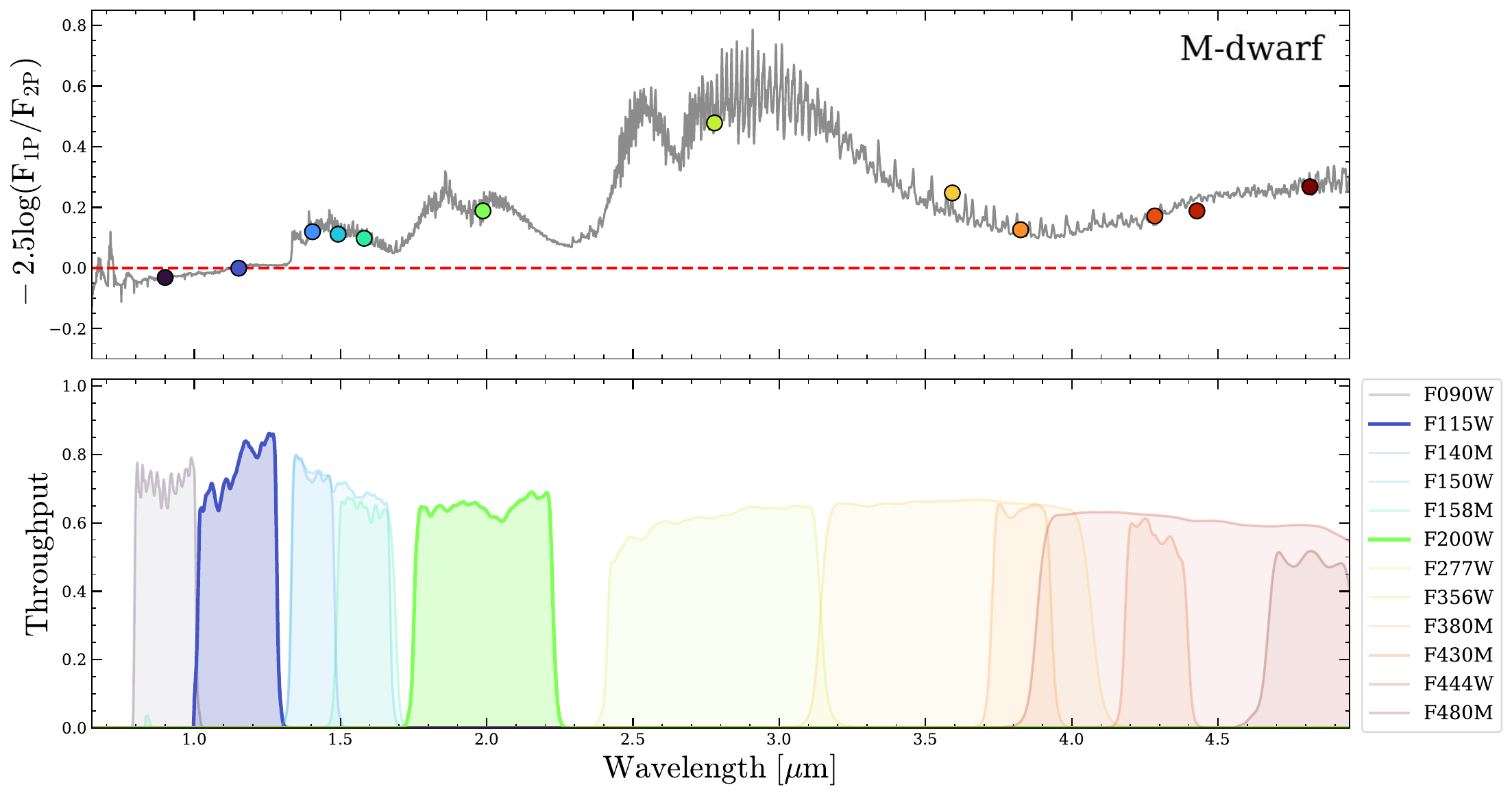} 
    \end{minipage} 
    \hfill 
    \begin{minipage}[h]{0.32\textwidth} 
        \centering 
        \includegraphics[width=\linewidth]{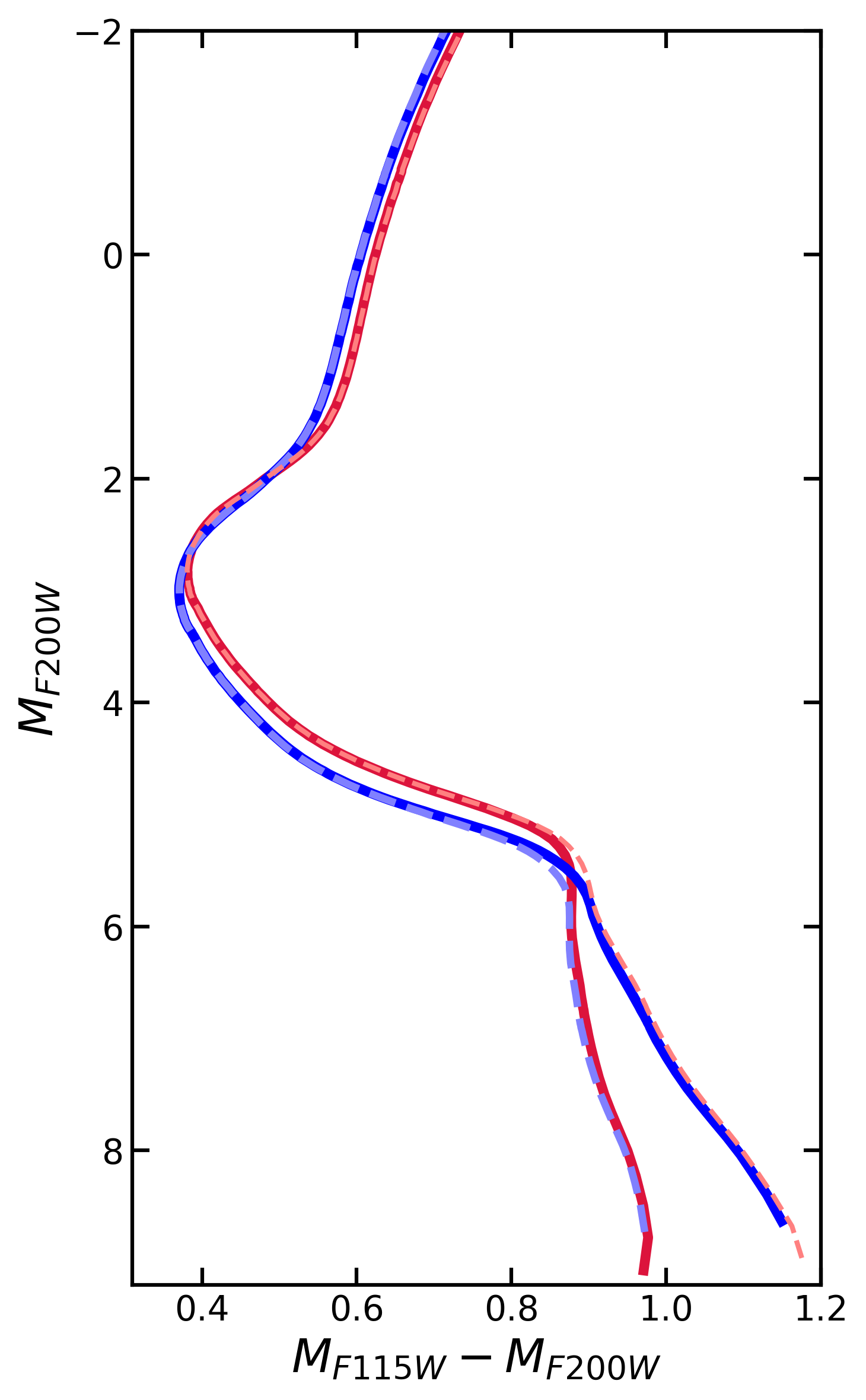} 
    \end{minipage}
    \caption{\emph{Left panels}: Flux ratio between the synthetic 1P and 2P spectra for stars with $\mathrm{[Fe/H]}=-1.5$, expressed as the corresponding magnitude difference, with the spectra normalised as $F_{\rm 1P}/F_{\rm 2P}$ for bright-MS stars (top) and for MS stars below the MS knee (middle). The filled circles mark the integrated magnitude differences computed within each bandpass by convolving the synthetic spectra with the respective filter transmission curves and then calculating the resulting flux ratios. The bottom-left panel shows the NIRISS filter transmission curves, where the specific passbands utilised in this work are highlighted with full opacity compared to the other semi-transparent profiles. The colours identifying the individual passbands are indicated in the legend.
    \emph{Right panel}: Dartmouth isochrones \citep{dotter2008a} with an age of 13\,Gyr, [Fe/H]$=-1.5$, and [$\alpha$/Fe]$=0.4$, transformed into the NIRISS photometric system. The isochrones extend down to stellar masses of $0.1\,M_\odot$. The crimson and blue colours distinguish models with primordial ($Y=0.246$) and enhanced ($Y=0.33$) helium abundances, respectively. For each helium content, models with different chemical compositions are also shown: the solid blue and dashed red curves include carbon and oxygen depletions of 0.5 and 0.9\,dex, respectively, together with a nitrogen enhancement of 1.2\,dex. The other models retain [O/Fe]$=0.4$ and solar carbon and nitrogen abundances.}
    \label{fig:bandpass}
\end{figure*}

In the last decade, numerous studies have investigated how variations in helium and light-element abundances among multiple stellar populations affect stellar models and isochrones in different photometric systems. These studies have explored Johnson–Cousins photometric bands \citep{sbordone2011a}, ground-based Ca--CN narrow-band filters \citep{lee2017}, the ACS and WFC3 filters aboard the HST \citep{dotter2015a, milone2018a}, the NIRCam aboard the JWST \citep{salaris2019a, milone2023a, milone2026a, ziliotto2023a}, Euclid filters \citep{milone2025a}, and filters designed for the Chinese Space Station Telescope \citep{li2022a}. In this section, we extend these investigations to the NIRISS photometric system.

 We investigate the expected signatures of multiple populations in NIRISS CMDs by applying the stellar models developed by \citet{dotter2008a} and the synthetic spectra by \citet{milone2023a} to the NIRISS filter set. 

We consider a representative GC with $\mathrm{[Fe/H]}=-1.5$, adopting the same 13~Gyr Dartmouth isochrones \citep{dotter2008a} and chemical compositions used in our previous analyses of JWST and Euclid photometry \citep{milone2023b, milone2025a}. The 1P and 2P models have $Y=0.246$ and $0.33$, respectively, with $\mathrm{[\alpha/Fe]}=0.4$; the 2P composition is characterized by enhanced N and depleted C and O ($\mathrm{[C/Fe]}=-0.5$, $\mathrm{[N/Fe]}=1.2$, $\mathrm{[O/Fe]}=-0.1$), relative to the 1P reference composition ($\mathrm{[C/Fe]}=\mathrm{[N/Fe]}=0.0$, $\mathrm{[O/Fe]}=0.4$). We use the synthetic spectra computed by \cite{milone2023b} at representative points along the isochrones and integrate them through the NIRISS passbands to predict the corresponding magnitudes. The resulting 2P magnitudes are then obtained relative to the 1P sequence, allowing us to quantify the sensitivity of NIRISS colours and magnitudes to the chemical differences associated with multiple populations.

The left panel of Figure\,\ref{fig:bandpass} shows the flux ratio of synthetic 1P and 2P spectra normalised to the same F115W flux (top and middle panels) together with the NIRISS filter transmission curves (bottom panel).
The top-left panel shows the synthetic spectra of bright MS stars above the knee, adopting the representative atmospheric parameters for 1P and 2P stars given in Paper I of (Teff, log g) = (5901 K, 4.50) and (6048 K, 4.48), respectively. At these luminosities, the spectral differences are primarily driven by the higher effective temperatures of helium-rich stars, which result from their enhanced mean molecular weight and more efficient nuclear burning \citep[][]{dantona2002a, dantona2005a, norris2004a}. 
The middle-left panel is obtained from the spectra of M-dwarfs from Paper I, for which we adopt $\log g=5.03$ and effective temperatures of $T_{\rm eff}=3762$~K and $3808$~K for the 1P and 2P models, respectively. In these cool stars, the spectral response to multiple-population chemistry is dominated primarily by variations in the oxygen abundance. Molecular absorption from TiO, CO, OH, and, most notably, H$_2$O produces pronounced spectral features at wavelengths $\gtrsim1.5 \,\mu$m, including the region sampled by F200W, whereas its impact is considerably weaker at shorter wavelengths such as those covered by F115W \citep{milone2012a, marino2024a}.

The right panel of Figure\,\ref{fig:bandpass} shows the 1P and 2P isochrones from the Dartmouth database \citep{dotter2008a} in the CMD constructed from the F115W and F200W NIRISS filters. As found for the NIRCam CMDs in Paper I, the separation between the two populations along the entire upper MS and RGB is primarily driven by helium variations, with helium-rich stars occupying a bluer locus. Below the MS knee, the separation is instead dominated by differences in oxygen abundance, with O-rich stars appearing bluer than O-poor stars at fixed luminosity. The overall behaviour is therefore consistent with that observed in the NIRCam CMDs, confirming the complementary sensitivity of these NIRISS filters to helium and light-element abundance variations along the MS.

As in the case of the NIRCam filters, the combination F090W$-$F277W would maximise the photometric separation between 1P and 2P M-dwarfs and late-K dwarfs. Nevertheless, to achieve a comparable signal-to-noise ratio within the proposed exposure time, the lower efficiency of both filters compared with F115W and F200W motivates our choice of the NIRISS passbands adopted here.

This choice is further motivated by the close correspondence between the F115W and F200W filters in the NIRISS and NIRCam systems, the latter being used to observe the primary fields (Paper I). This similarity enables a more homogeneous analysis of the photometry across the fields observed with NIRISS and NIRCam.

\section{Photometric Diagrams}\label{sec:CMDs}
This section presents the CMDs of stars in the fields of view of the GCs under study, highlighting their most prominent photometric features. Section\,\ref{subsec:GO8960cmd} focuses on the CMDs obtained from NIRISS observations acquired through GO-8960, while Section\,\ref{subsec:wCen} presents the CMDs of $\omega$\,Centauri obtained from both NIRISS and NIRCam observations.

\subsection{CMDs from GO-8960}\label{subsec:GO8960cmd}
\begin{figure*}
    \centering
    \includegraphics[width=.32\linewidth]{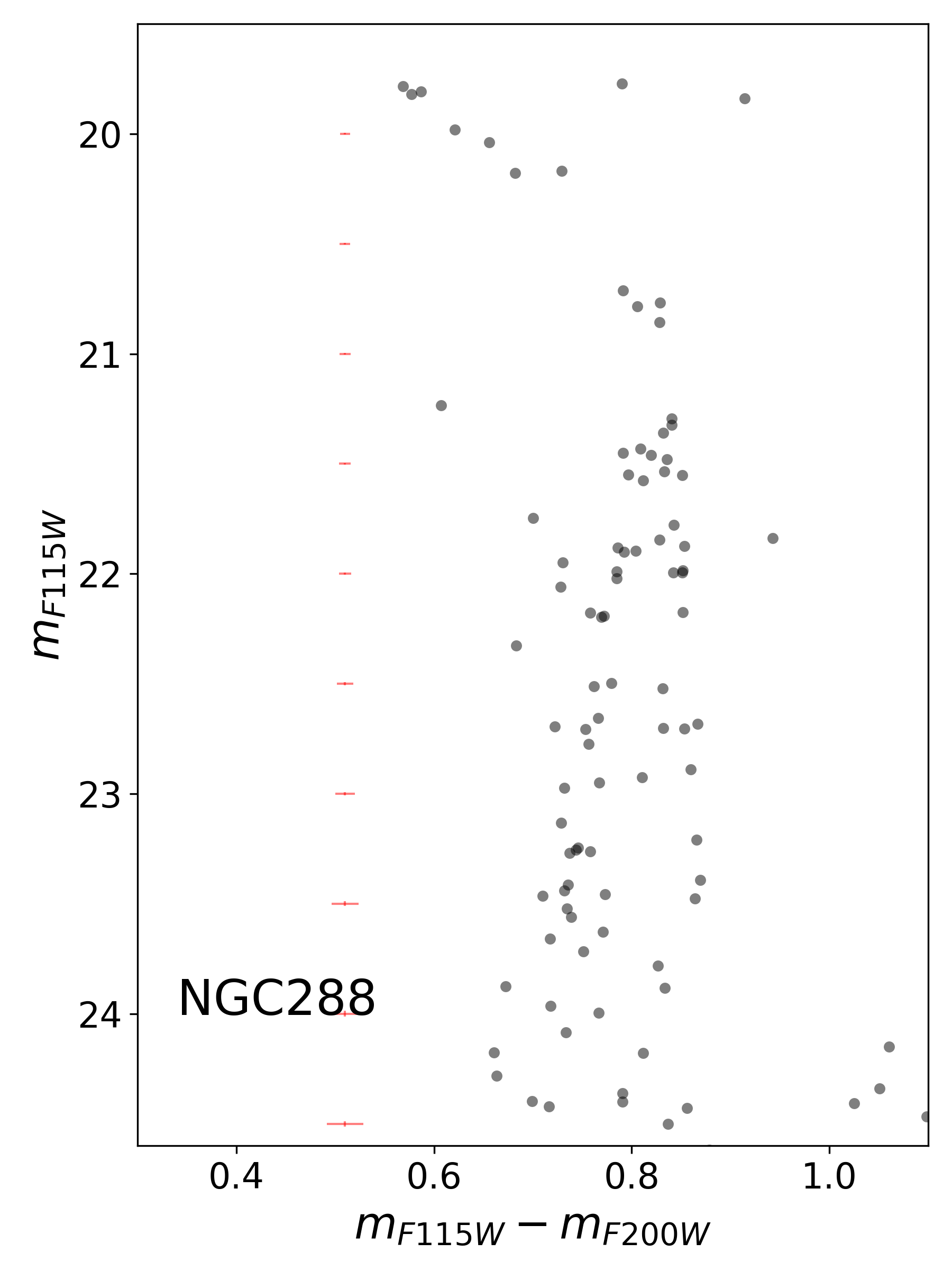}    
            \includegraphics[width=.32\linewidth]{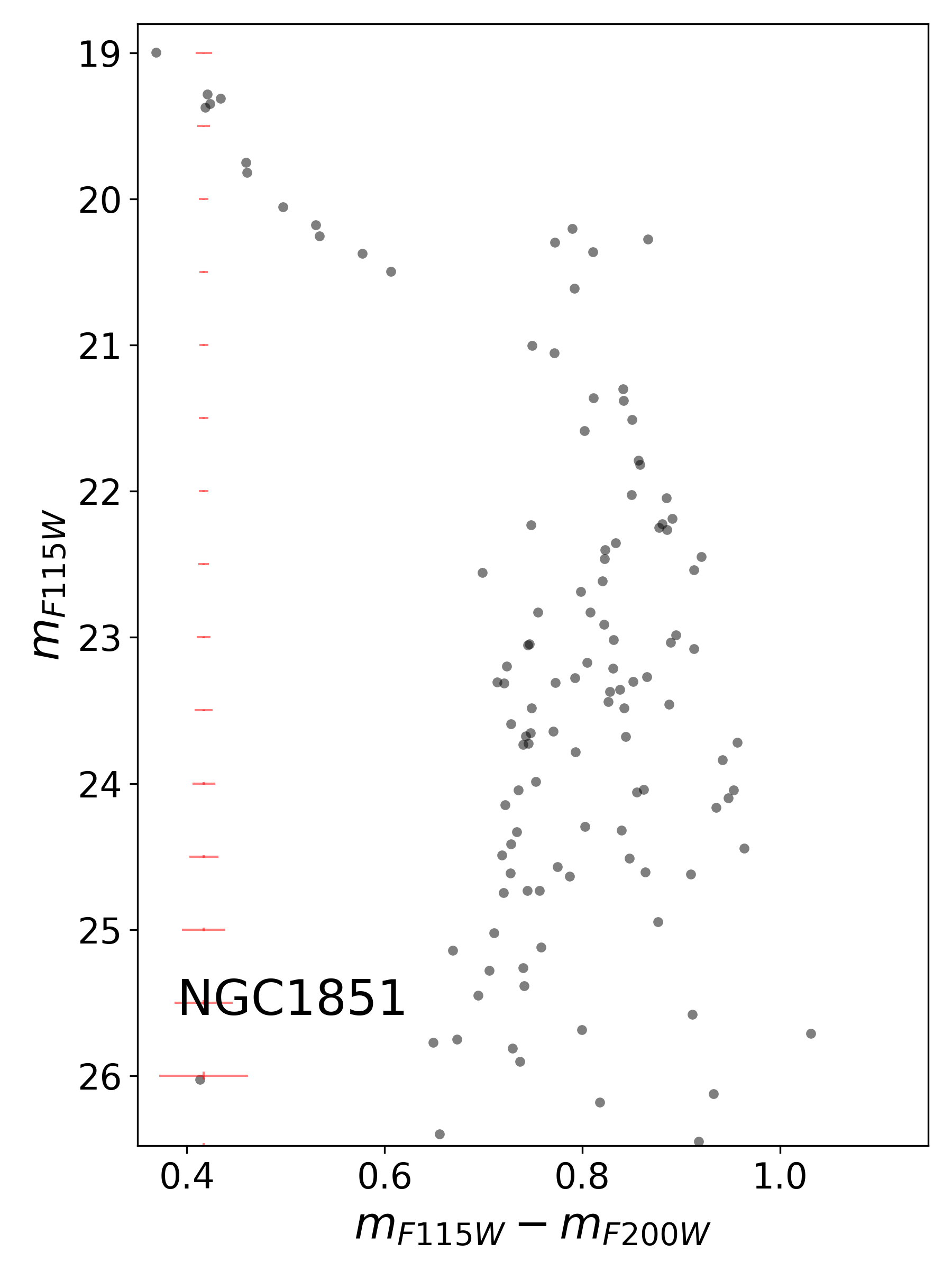}    
        \includegraphics[width=.32\linewidth]{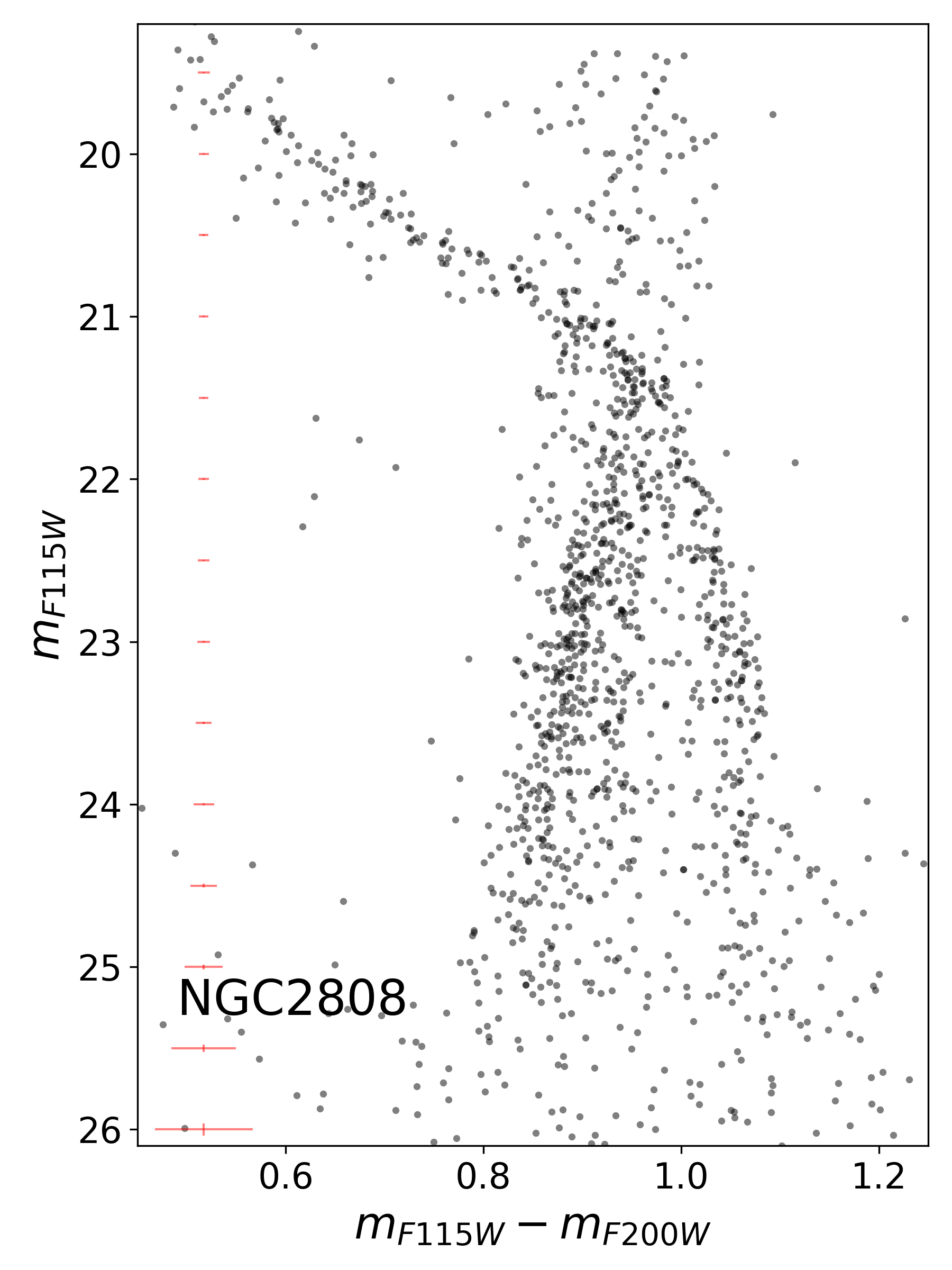}   
            \includegraphics[width=.32\linewidth]{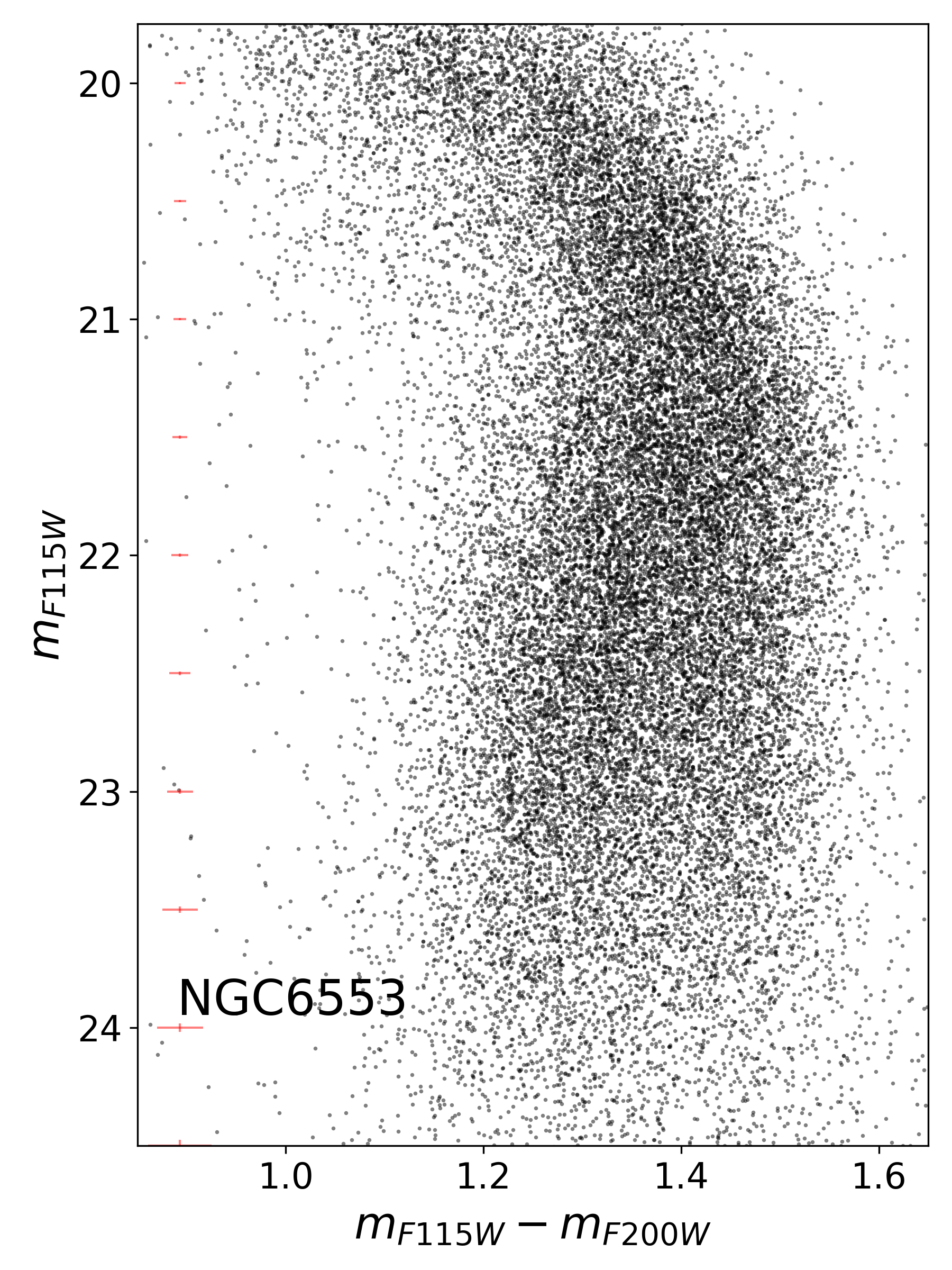}  
            \includegraphics[width=.32\linewidth]{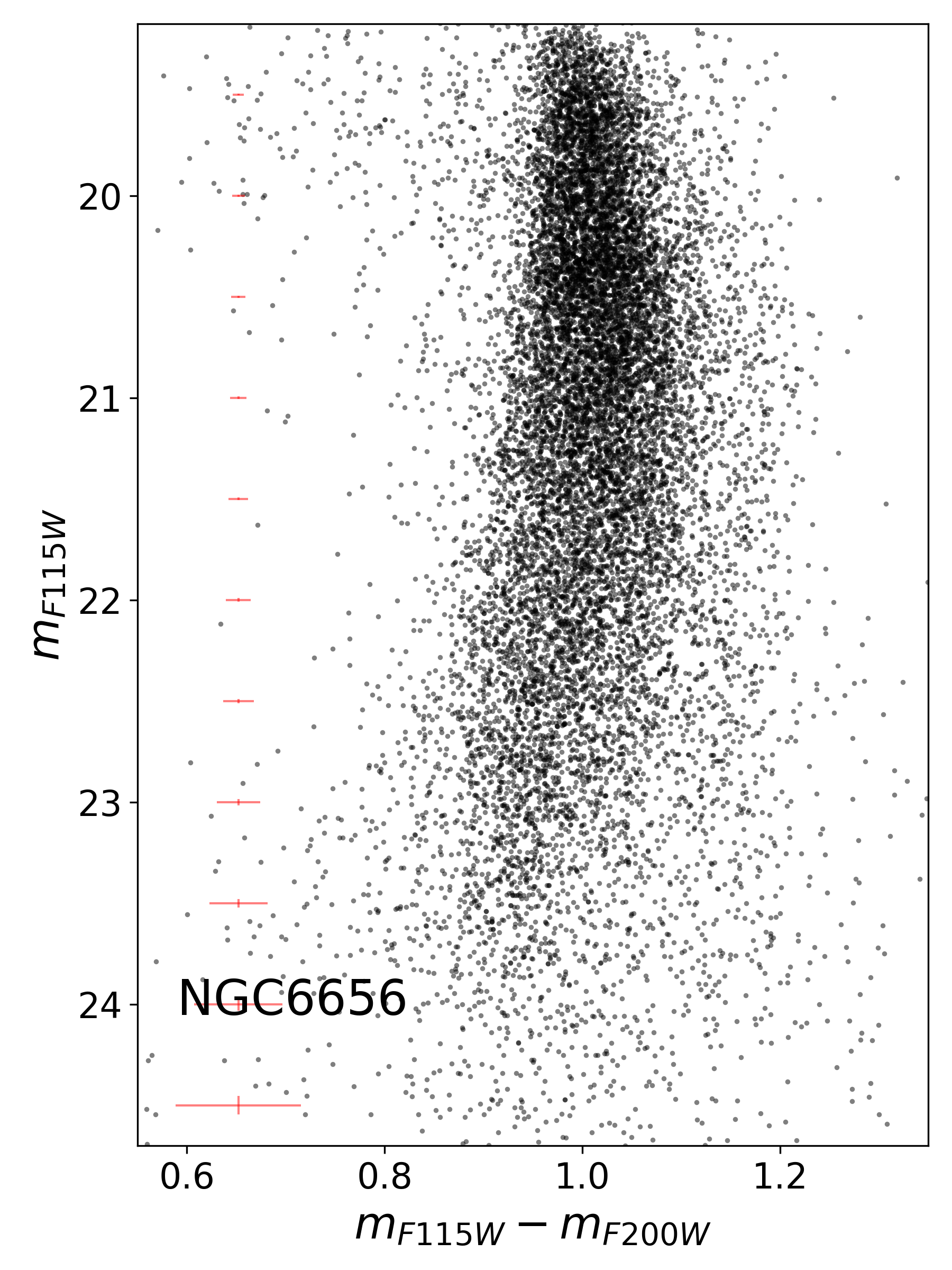} 
            \includegraphics[width=.32\linewidth]{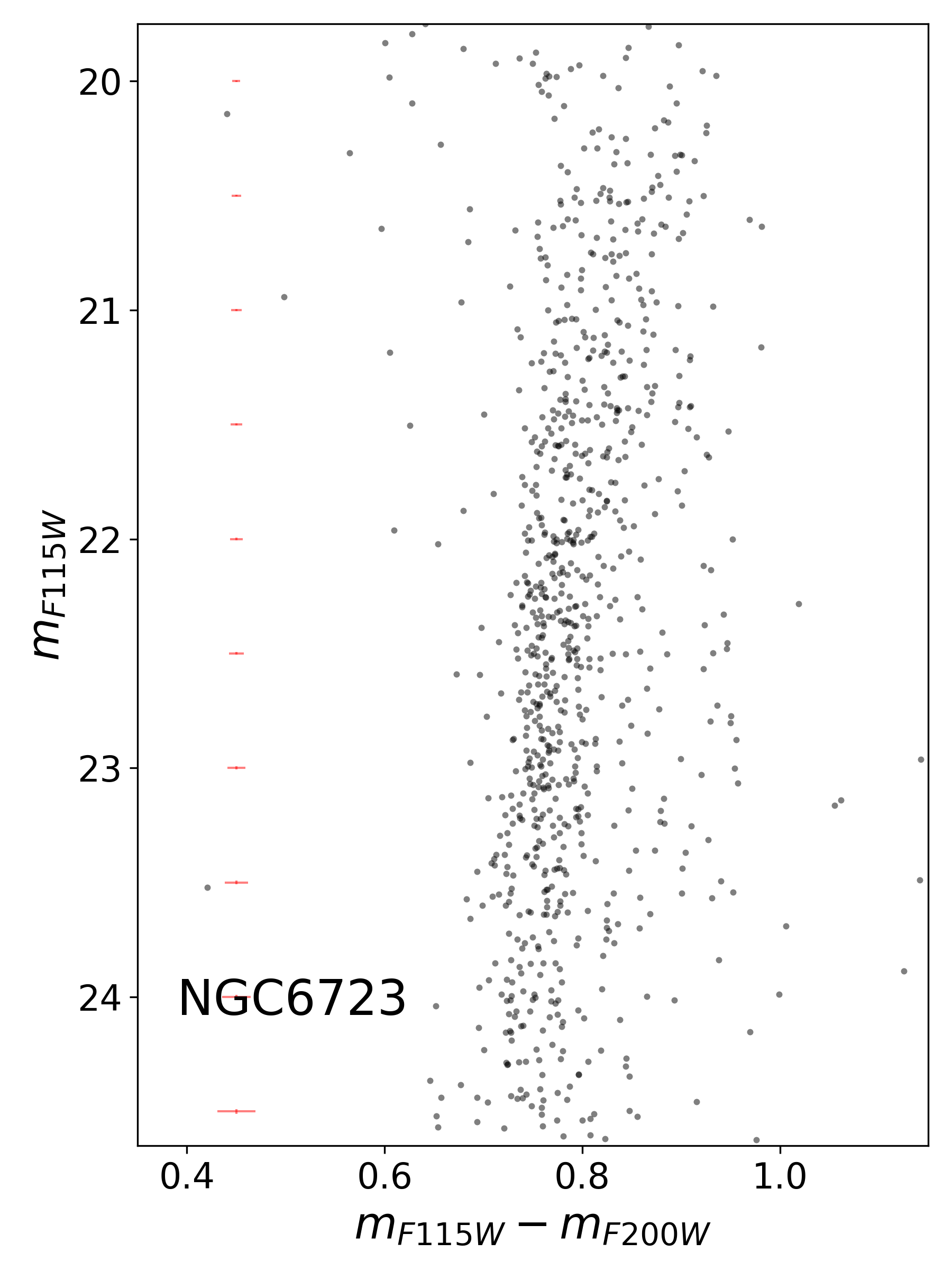} 
                  
\caption{CMDs of stars in the fields of view of NGC\,288, NGC\,1851, NGC\,2808, NGC\,6553, NGC\,6656 and NGC\,6723 from NIRISS photometry arranged in alphabetical order.}
    \label{fig:CMDs}
\end{figure*}

Figure\,\ref{fig:CMDs} presents the $m_{\rm F115W}$ versus $m_{\rm F115W}-m_{\rm F200W}$ CMDs derived from the GO-8960 NIRISS data. The top row shows, for the first time, CMDs reaching very low-mass stars ($\sim 0.1\,M_{\odot}$) in the outskirts of NGC\,288, NGC\,1851, and NGC\,2808. A visual inspection reveals that these CMDs exhibit the same main features identified in the more central regions analysed in Paper I.

The most prominent feature is the intrinsic colour spread below the MS knee, which increases, at a fixed magnitude offset from the knee, from NGC\,288 to NGC\,1851 and NGC\,2808 (Figure\,\ref{fig:CMDs}). This trend closely mirrors that observed in the more central regions. The lower MS of NGC\,2808 is clearly split into distinct sequences, with the bluest component exhibiting an additional bimodal colour distribution over the magnitude range $m_{\rm F115W} \sim 22.5$--$24.5$. The lower MS of NGC\,288 also appears consistent with a bimodal colour distribution, in agreement with the NIRCam data discussed in Paper I. Above the MS knee, the NIRISS observations confirm the broad colour spread associated with the multiple sequences in NGC\,2808. By contrast, the upper MSs of NGC\,288 and NGC\,1851 are sparsely populated and consistent with a single isochrone.

The bottom panels of Figure\,\ref{fig:CMDs} show the CMDs of stars in the fields of view of NGC\,6553, NGC\,6656, and NGC\,6723. Unlike the observations of the other clusters, the NIRISS data analysed here for NGC\,6656 probe a region substantially closer to the cluster centre than the NIRCam observations presented in Paper I, resulting in a more crowded stellar field. Because of saturation, the CMD includes only stars fainter than the MS knee. In this magnitude range, cluster members exhibit a nearly continuous colour distribution. We also identify a much broader, less densely populated sequence, composed primarily of background bulge stars at colour $\sim 1.2$.

In contrast, the NIRISS observations of NGC\,6553 and NGC\,6723 sample the cluster outskirts, where strong field-star contamination makes it difficult to disentangle the intrinsic features of the cluster CMDs from those of the field-star population.

\subsection{\texorpdfstring{$\omega$}{ω} Centauri}\label{subsec:wCen}

\begin{figure*}
    \centering
    \includegraphics[width=.99\linewidth]{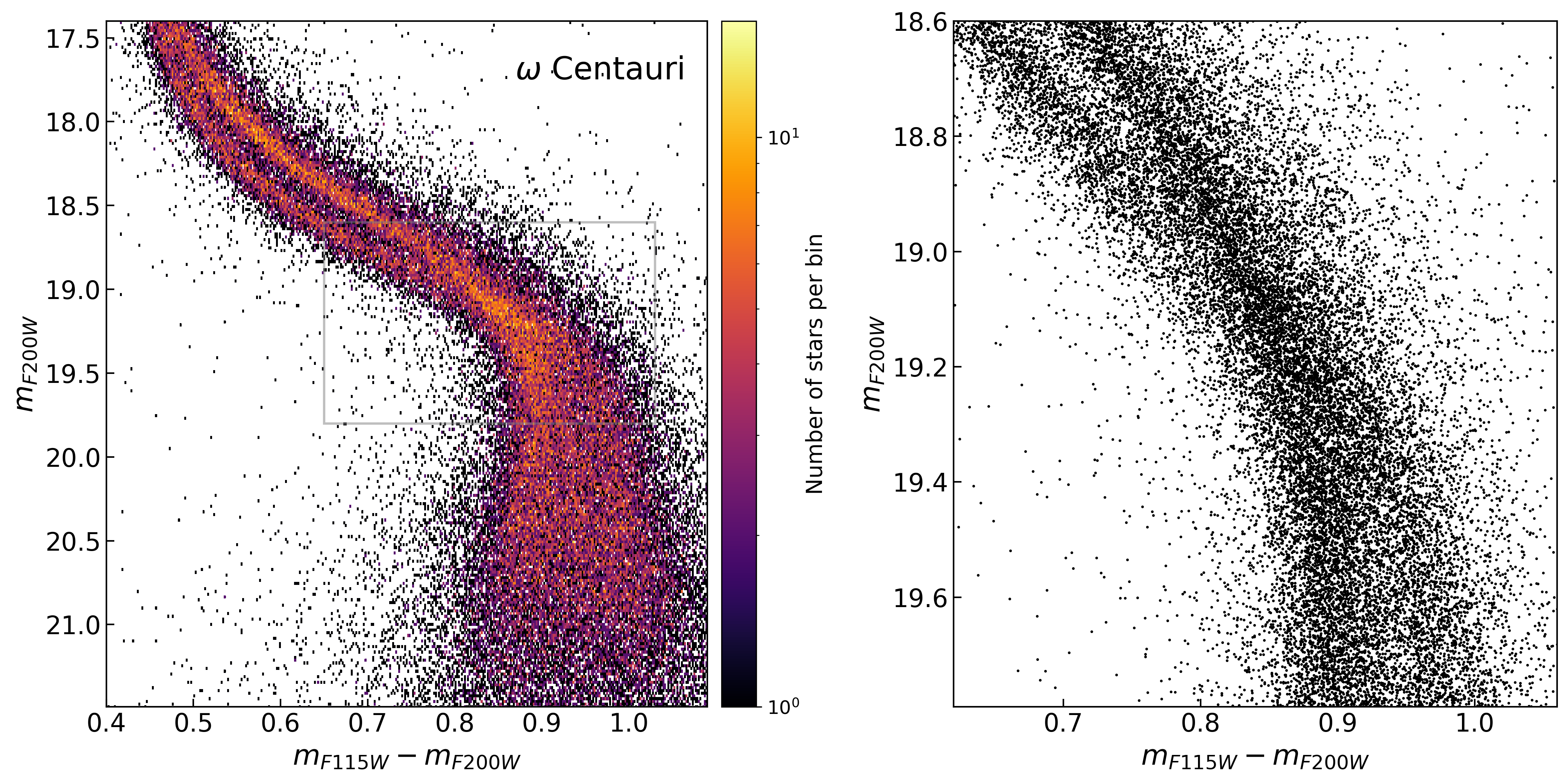}        
    \caption{Hess diagram for stars in the central field of $\omega$ \,Centauri from NIRCam photometry (left). The right panel shows a zoom-in of the region around the MS knee, indicated by the rectangle in the left panel.}
    \label{fig:wCenNIRCam}
\end{figure*}

The $m_{\rm F200W}$ versus $m_{\rm F115W}-m_{F200W}$ Hess diagram of $\omega$\,Centauri from NIRCam photometry (left panel of Figure\;\ref{fig:wCenNIRCam}) comprises all the main features observed in the NIR CMDs of GCs studied in Paper\,I. Above the MS knee, the blue and red MS components are clearly distinguishable, along with a more continuous stellar distribution extending redward of the red MS. Below the knee, the $m_{\rm F115W}-m_{\rm F200W}$ colour distribution becomes more continuous, with no clearly distinguishable discrete MS components, although most stars lie on the blue side of the distribution.

As highlighted in the right panel of Figure\;\ref{fig:wCenNIRCam}, which shows a zoomed-in view of the CMD around the MS knee, the colour distribution narrows slightly above the knee. Comparison with theoretical isochrones indicates that the relative colour ordering of the main stellar populations reverses in this regime. This phenomenon has been observed in both Type-I GCs, whose stars share the same heavy-element abundances \citep{milone2012a, milone2026a}, and $\omega$\,Centauri, based on both {\it HST} near-infrared photometry \citep{milone2017b} and NIRCam photometry in the F115W and F277W bands \citep{ziliotto2026a}. This colour reversal arises because 2P stars, which are helium-enhanced and oxygen-depleted relative to 1P stars, appear bluer than 1P stars above the MS knee but redder below it. Above the knee, the $m_{\rm F115W}-m_{\rm F200W}$ colour is strongly influenced by the effective temperature, which depends on the helium abundance. Below the knee, in contrast, the colour is strongly affected by molecular absorption involving oxygen-bearing molecules, which alters the relative colours of the two populations.

\begin{figure*}
    \centering
    \includegraphics[width=.49\linewidth]{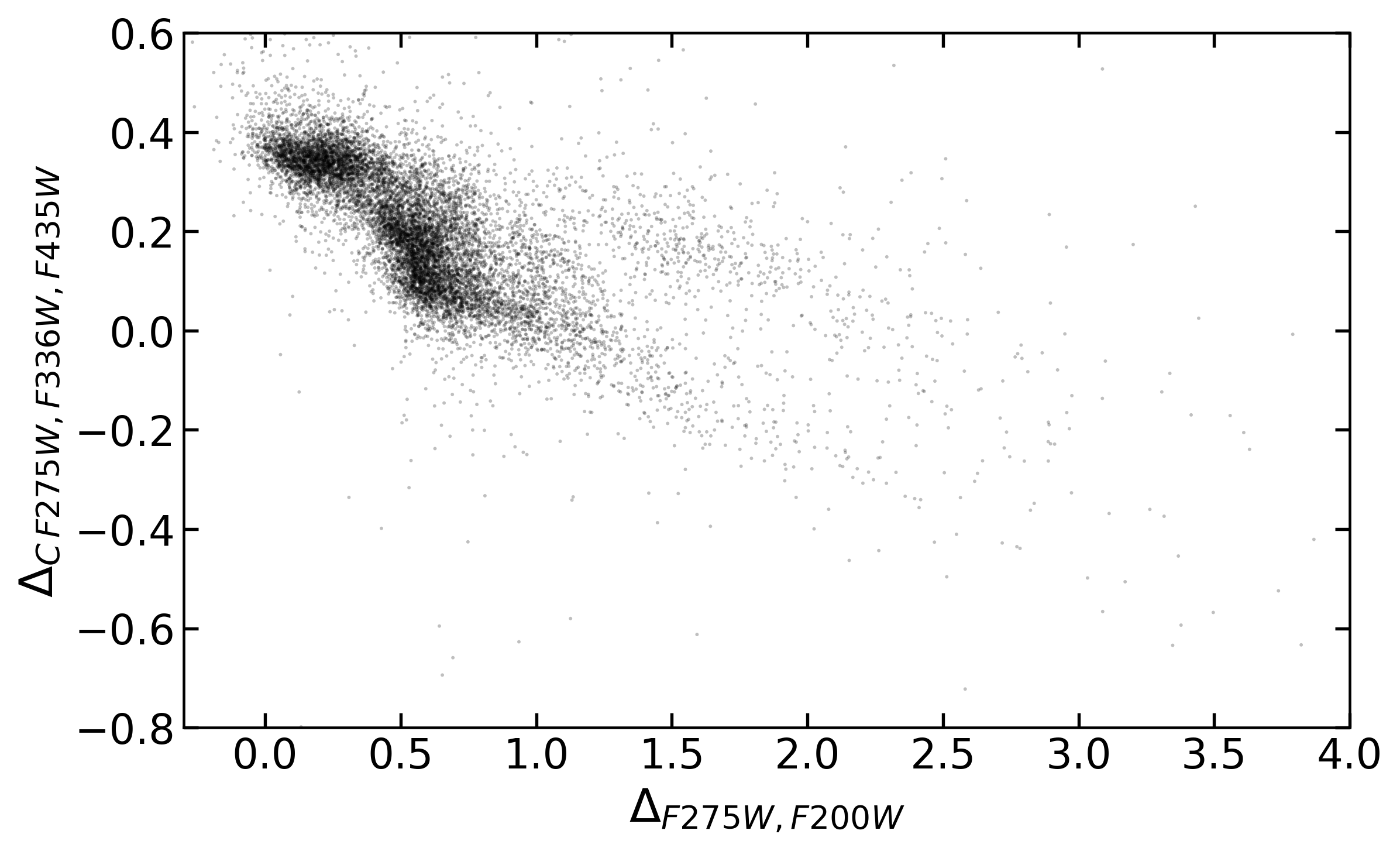}       \includegraphics[width=.49\linewidth]{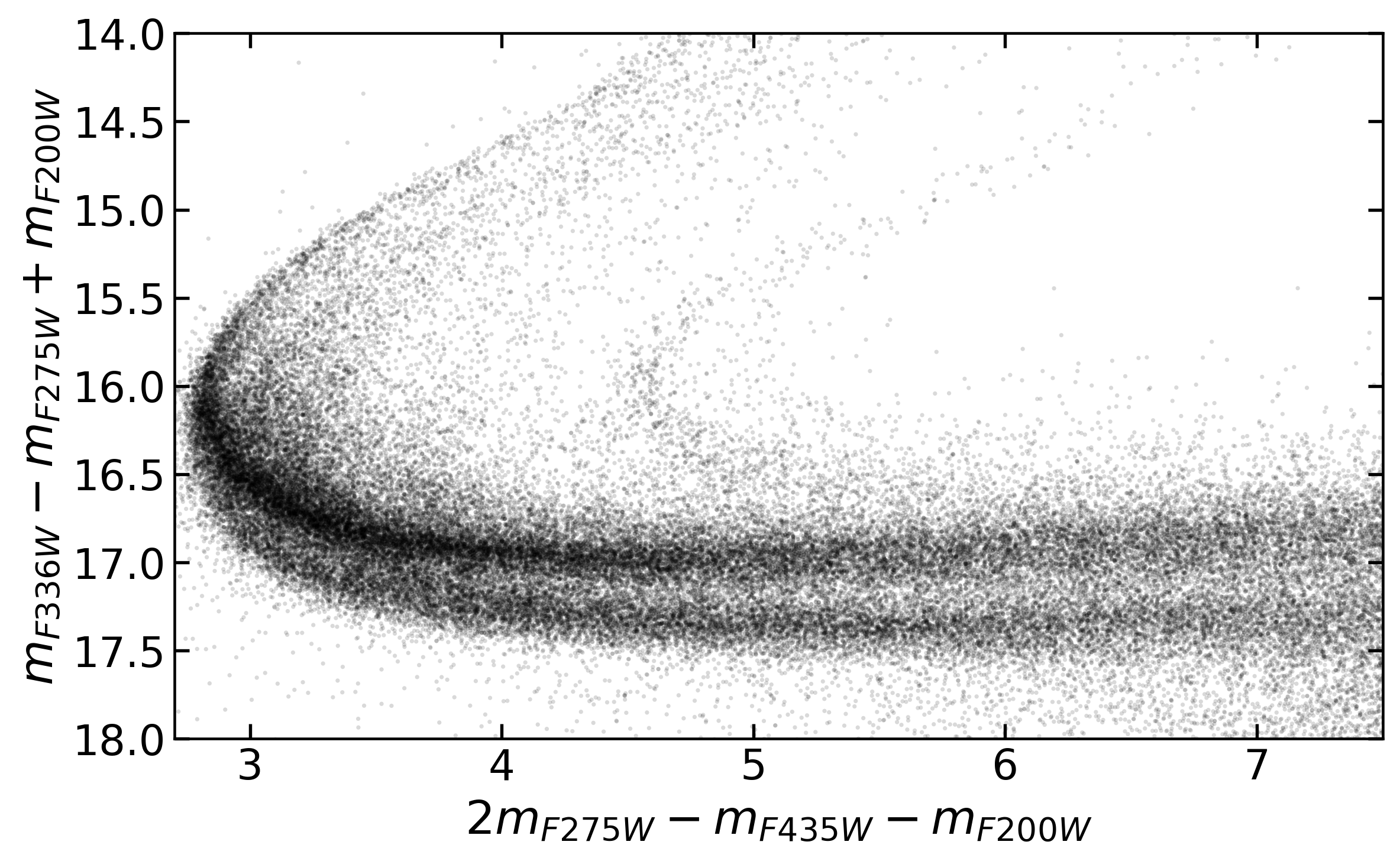}     
    \caption{$\Delta_{C \rm F275W,F336W,F435W}$ vs.\,$\Delta_{\rm F275W,F200W}$ ChM for MS stars with $17.8<m_{\rm F200W}<18.3$ in the central field of $\omega$\,Centauri (left). $m_{F336W}-m_{\rm F275W}+m_{\rm F200W}$ vs.\,$2 m_{\rm F275W}-m_{\rm F435W}-m_{\rm F200W}$ (right). }
    \label{fig:wCenChM}
\end{figure*}

The combination of JWST near-infrared photometry with HST ultraviolet and optical observations opens new possibilities for investigating the complex stellar populations of $\omega$\,Centauri. Figure\, \ref{fig:wCenChM} illustrates the potential of this approach through two photometric diagnostics that exploit the different wavelength sensitivities of the available filters. The left panel presents a chromosome map (ChM) for MS stars, constructed using pseudo-colours obtained by verticalising the corresponding stellar sequences relative to their fiducial boundaries \citep[see][]{milone2017a}. By enhancing the photometric signatures of chemical abundance variations, this diagram provides an effective means of disentangling stellar populations that are only partially resolved in the NIRCam CMD. The resulting stellar distribution is qualitatively similar to that obtained by \citet{ziliotto2026a}, although the second pseudo-colour is defined using F200W rather than F277W. As in the ChM presented by \citet{ziliotto2026a} and the ChM for red-giant branch (RGB) stars \citep{milone2017a}, metal-poor 1P stars, which are characterised by nearly primordial helium abundances and low nitrogen content, are concentrated around the origin. In contrast, stars with enhanced helium and nitrogen abundances populate an extended sequence toward larger values of both pseudo-colours, while the more metal-rich populations contribute to a complex distribution of stellar groups and sequences extending toward the lower-right region of the diagram. 
The right panel displays the $m_{F336W}-m_{\rm F275W}+m_{\rm F200W}$ vs.\,$2 m_{\rm F275W}-m_{\rm F435W}-m_{\rm F200W}$ pseudo-CMD, in which a different combination of HST and JWST magnitudes brings out the intricate morphology of the multiple populations across the upper MS and SGB. 

\section{Main-Sequence Width as a Tracer of Internal Helium and Oxygen Variations}\label{sec:MSwidth}
The broadening of evolutionary sequences in CMDs, such as the MS, RGB, and asymptotic giant branch (AGB), as measured using appropriate photometric colours or pseudo-colours, provides a proxy for the extent of internal star-to-star chemical variations. These broadening measurements can therefore be used to investigate the relationships between multiple populations and the global properties of their host GCs.

The isochrones presented in Section\,\ref{subsec:MPsNIRISS} account for the chemical compositions of 1P and 2P stars and show that the width of the upper MS of GCs in F115W$-$F200W CMDs is primarily sensitive to internal helium variations, whereas the colour broadening below the MS knee is mainly driven by internal oxygen variations \citep[see also][]{milone2012a, milone2018a, dotter2015a, dondoglio2022a, marino2024b}. In this section, we investigate the MS widths of the studied GCs and use these measurements to constrain the relationships between multiple populations and the properties of their host GCs.

\subsection{Measurement of the Main-Sequence Width}
In a given GC, the MS colour width varies significantly with stellar luminosity. To determine the MS broadening both above and below the MS knee, we first identified its position.

\begin{figure}
    \centering
    \includegraphics[height=1\linewidth]{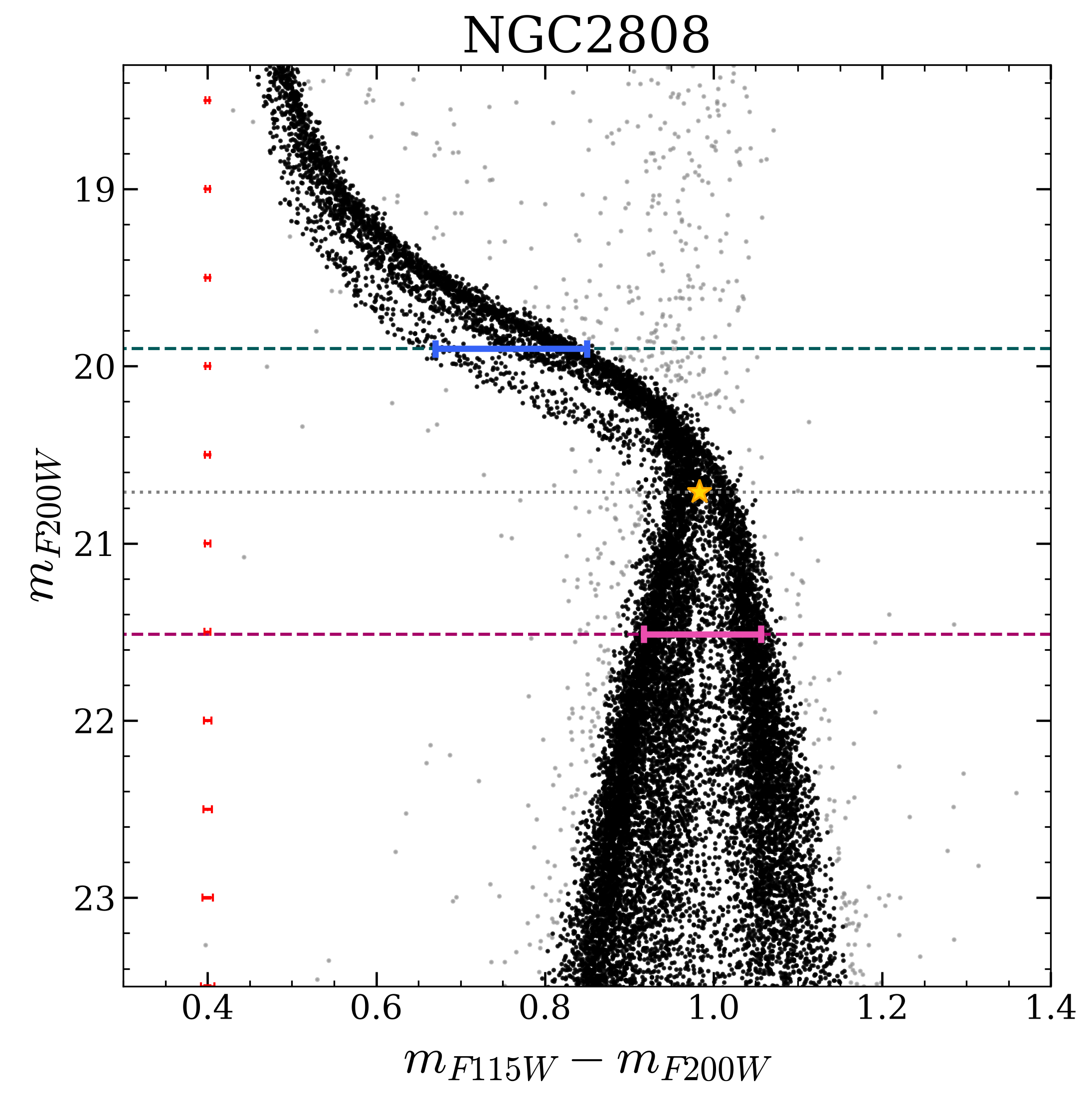}
    \caption{Reproduction of the NIRCam CMD of NGC\,2808 from Paper\,I, with the stars used to estimate the MS broadening coloured black. The star symbol marks the estimated position of the MS knee, whose magnitude is indicated by the grey dotted line. The teal and crimson dotted lines mark the magnitude levels used to measure the MS broadening above and below the MS knee, $W^{\rm thigh}_{F115W-F200W}$ and $W^{\rm calf}_{F115W-F200W}$, respectively. The solid blue line indicates the maximum horizontal width of the upper-MS ($W^{\rm thigh}_{F115W-F200W}$) and the solid pink line the horizontal width of the lower-MS ($W^{\rm calf}_{F115W-F200W}$), both after the colour distribution is verticalised.}
    \label{fig:NGC2808_slices}
\end{figure}

To determine it for each GC (starred symbol in Fig.\,\ref{fig:NGC2808_slices} for NGC\,2808, used as a test case), we started tracing the fiducial line for each GC using a narrow moving window along the $m_{\rm F200W}$ axis of width $\pm 0.04$ mag, with a sampling step of $\delta m = 0.02$ mag. The median colour value was then calculated for each magnitude interval, generating a discrete profile of the fiducial line subsequently smoothed using a Gaussian smoothing fraction of $\sigma = 0.08$ over 3 iterations. This process minimised the impact of residual asymmetries, ensuring the continuity and mathematical derivability of the profile, which are essential to accurately compute its local curvature. Specifically, the MS knee is defined as the point of maximum curvature along the smoothed fiducial line.

In particular, we defined a Region of Interest (RoI) including the fiducial-line points with colours $(m_{\rm F115W}-m_{\rm F200W})> (m_{\rm F115W}-m_{\rm F200W})_{\rm max}-0.2$, where $(m_{\rm F115W}-m_{\rm F200W})_{\rm max}$ is the maximum (reddest) colour of the smoothed fiducial line. Within this RoI, we slid a 0.5-mag-wide window along the magnitude axis. For each window position, we connected the two endpoints of the fiducial-line portion inside that window with a straight line and measured the maximum orthogonal distance between the fiducial line and this chord. The MS knee was then identified as the point where this distance reaches its maximum, corresponding to the location of the strongest curvature of the fiducial line. We note that, because the fiducial line traces the median ridge of all stellar populations combined, the resulting MS knee represents an average location across the different stellar populations, and therefore appears slightly fainter than the knee of the dominant 1P sequence alone.

To quantify the MS colour width, we selected two F200W magnitude levels, one above and one below the MS knee, which we denote as $m_{\rm F200W}^{\rm thigh}$ and $m_{\rm F200W}^{\rm calf}$, respectively. These levels are indicated by the dashed lines in the CMD of NGC\,2808 shown in Fig.~\ref{fig:NGC2808_slices}. To determine $m_{\rm F200W}^{\rm thigh}$, we rely on the isochrone analysis presented in Paper I and in Section\,\ref{subsec:MPsNIRISS}, which shows that the F115W$-$F200W colour separation between 1P and 2P stars increases towards fainter magnitudes from the MS turnoff, where the isochrones overlap. The colour separation then reaches a maximum before decreasing significantly towards the MS knee, where the 1P and 2P sequences converge. Since our observations cover the entire upper MS, we defined $m_{\rm F200W}^{\rm thigh}$ as the F200W magnitude at which the MS colour width reaches its maximum above the MS knee. To identify this magnitude, we measured the MS colour width at multiple magnitude levels spanning the region between the turnoff and the knee, and we adopted the value corresponding to the maximum width. Conversely, determining $m_{\rm F200W}^{\rm calf}$ requires balancing the need to probe fainter magnitudes, where the MS broadening is more pronounced, against the detection limit of the observations. We therefore adopted a uniform value of $m_{\rm F200W}^{\rm calf}$ for all GCs, corresponding to a magnitude 0.8 mag below the MS knee.

We then measured the corresponding MS colour widths, $W^{\rm thigh}_{\rm F115W-F200W}$ and $W^{\rm calf}_{\rm F115W-F200W}$, defined as the lengths of the segments shown in the figure.
Both colour widths are defined as the difference between the $\rm 96^{th}$ and $\rm 4^{th}$ percentiles of the verticalised $m_{\rm F115W}-m_{\rm F200W}$ colour distribution, obtained by subtracting from the colour of each star the colour of the fiducial line at the corresponding $m_{\rm F200W}$ magnitude. $W^{\rm thigh}_{\rm F115W-F200W}$ was measured over a $\pm 0.25$ mag slice centered at the magnitude of maximum broadening, $m_{\rm F200W}^{\rm thigh}$. In contrast, $W^{\rm calf}_{\rm F115W-F200W}$ was computed over a 0.50 mag slice extending toward brighter magnitudes from $m_{\rm F200W}^{\rm calf}$. For both values, the associated $1\sigma$ uncertainties were determined using 1000 bootstrap iterations. 

\subsection{Main-Sequence Widths and Internal Chemical Variations}

The values of $W^{\rm thigh}_{\rm F115W-F200W}$ for NIRCam data are listed in Table\,\ref{tab:broadening} and range from 
$\sim$0.05 mag in NGC\,288 to $\sim 0.17$ mag in NGC\,2808.
 
In this context, Terzan\,5 deserves particular attention, as it hosts two main stellar components. Alongside its $\sim 12$--$13$ Gyr-old populations, the cluster contains significantly younger and more metal-rich stars, with super-solar iron abundances. These populations define distinct MSs in the F115W-F200W CMD \citep{ferraro2009a, massari2014a, zullo2026a, milone2026a}.
To assess the impact of these distinct populations on the measured MS width, we performed two separate measurements: one including all stars and the other restricted to the metal-poor sequences. When the entire stellar sample is considered, we obtain $W^{\rm thigh}_{F115W-F200W}=0.186\pm 0.003$ mag, significantly larger than the values measured for the other GCs in our sample. By contrast, excluding the young, metal-rich component reduces the width to $0.117\pm 0.001$ mag, bringing it in line with those measured for other massive GCs.

The analysis of the MS widths below the knee in the studied GCs also reveals significant cluster-to-cluster variations in $W^{\rm calf}_{F115W-F200W}$, ranging from $\sim 0.07$ mag in NGC\,288 to $\sim 0.16$ mag in $\omega$\,Centauri (single values are reported in Table \ref{tab:broadening}).

\begin{figure}
    \centering
    \includegraphics[height=.75\linewidth]{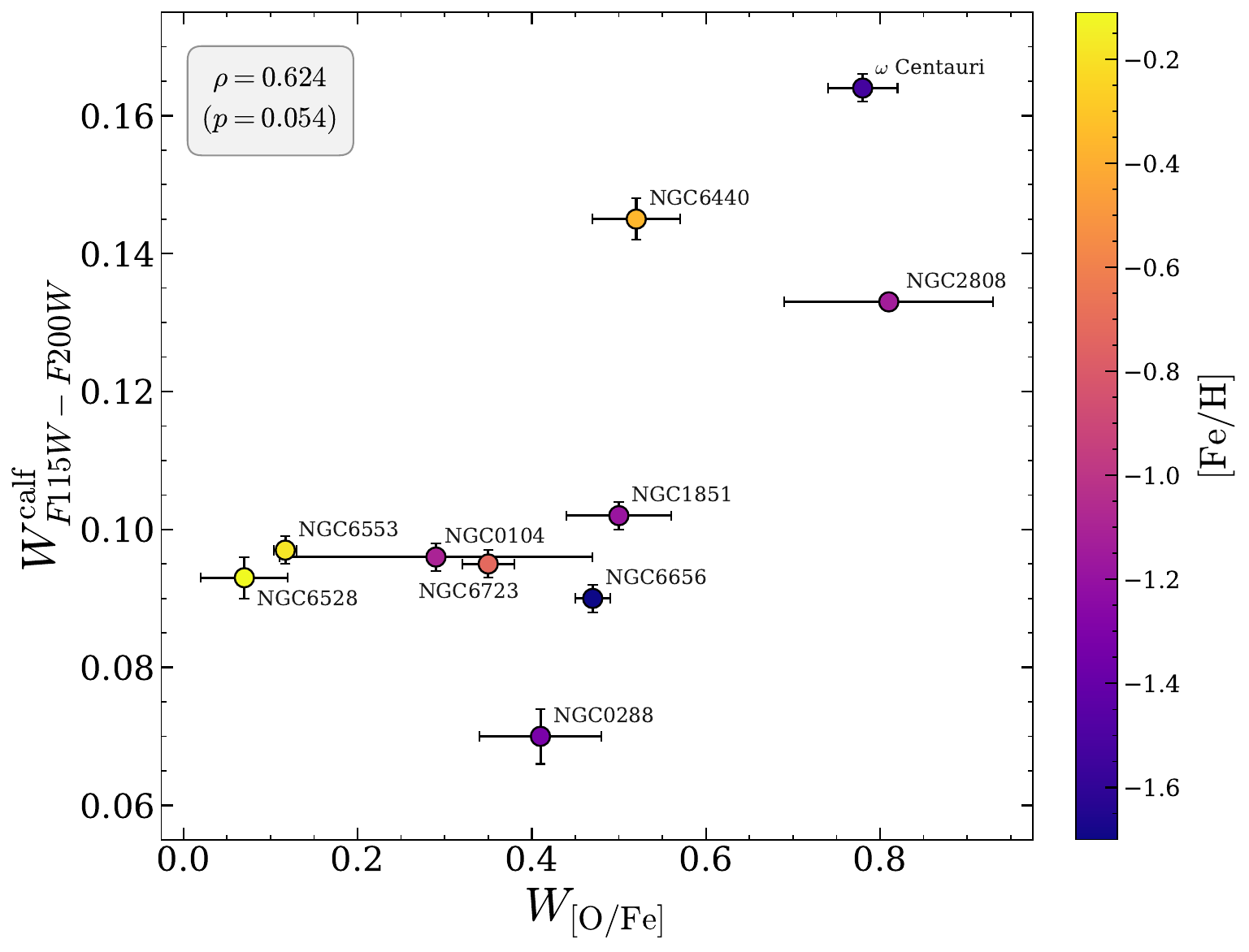}
    \caption{Relation between the lower-MS width, $W^{\rm calf}_{\rm F115W-F200W}$, and the internal oxygen abundance spread, $W_{\rm [O/Fe]}$, for the studied GCs. The points are colour-coded by the metallicity of the GC \citep[from][]{harris2010a}. The $W_{\rm [O/Fe]}$ values adopted for each cluster, together with their corresponding references, are listed in Table \ref{tab:broadening}.}
    \label{fig:WOFe}
\end{figure}

To investigate the connection between MS widths and the internal oxygen variations associated with multiple populations, we compared $W^{\rm calf}_{F115W-F200W}$ with the internal [O/Fe] spread measured from spectroscopic observations of RGB stars (Figure \ref{fig:WOFe}). Specifically, we adopted the quantity $W_{\rm [O/Fe]}$, defined by \cite{dondoglio2025a} as the difference between the $90^{\rm th}$ and $10^{\rm th}$ percentiles of the [O/Fe] distribution, to quantify the oxygen spread. For NGC\,104, NGC\,288, NGC\,1851, NGC\,2808, NGC\,6656, and $\omega$\,Centauri, we adopted the values derived by Dondoglio and collaborators from the spectroscopic abundances. For NGC\,6440, NGC\,6528, NGC\,6553, and NGC\,6723, we derived $W_{\rm [O/Fe]}$ directly from the abundance measurements presented by \cite{munoz2017a, munoz2018a, bartolomei2026a, arringada2016a}.

\subsection{Main-Sequence Widths and Globular Cluster Mass}

\begin{figure*}
    \begin{minipage}[c]{0.48\textwidth} 
    \centering \includegraphics[width=\linewidth]{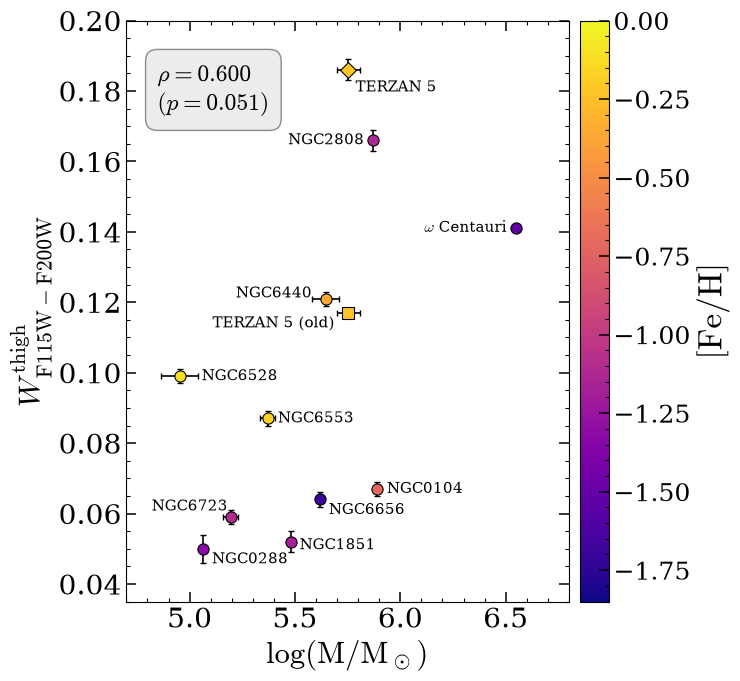} 
    \end{minipage} 
    \hfill 
    \begin{minipage}[c]{0.48\textwidth} 
    \centering \includegraphics[width=\linewidth]{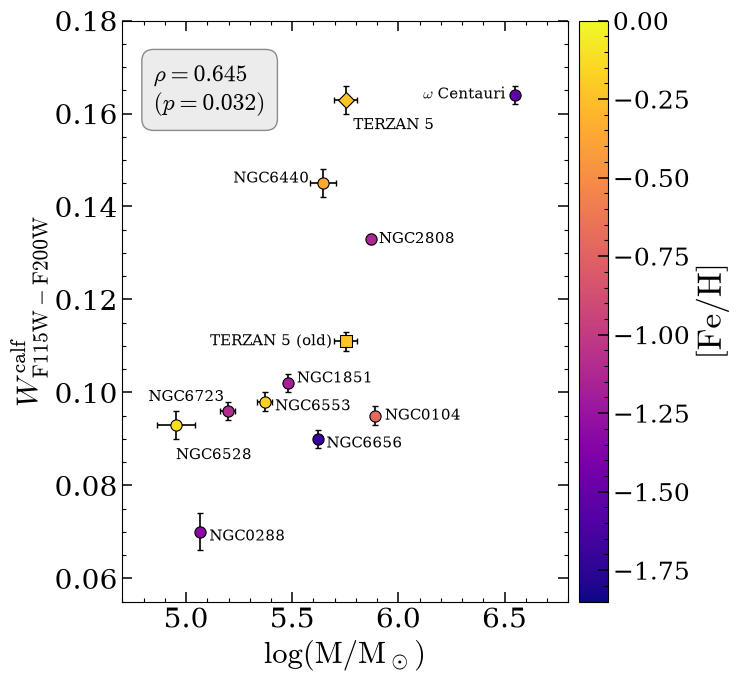} 
    \end{minipage}
    \begin{minipage}[c]{0.48\textwidth} 
    \centering \includegraphics[width=0.99\linewidth]{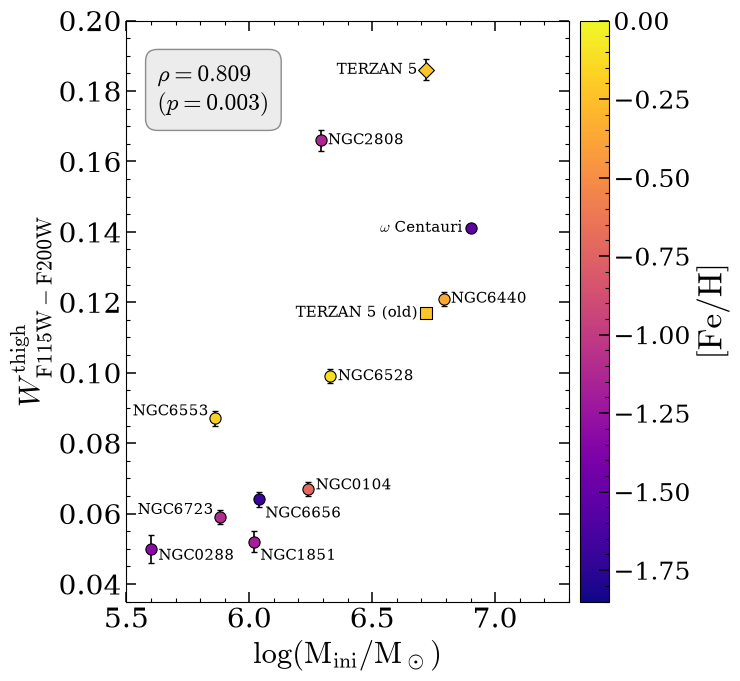} 
    \end{minipage} 
    \hfill 
    \begin{minipage}[c]{0.48\textwidth} 
    \centering \includegraphics[width=0.99\linewidth]{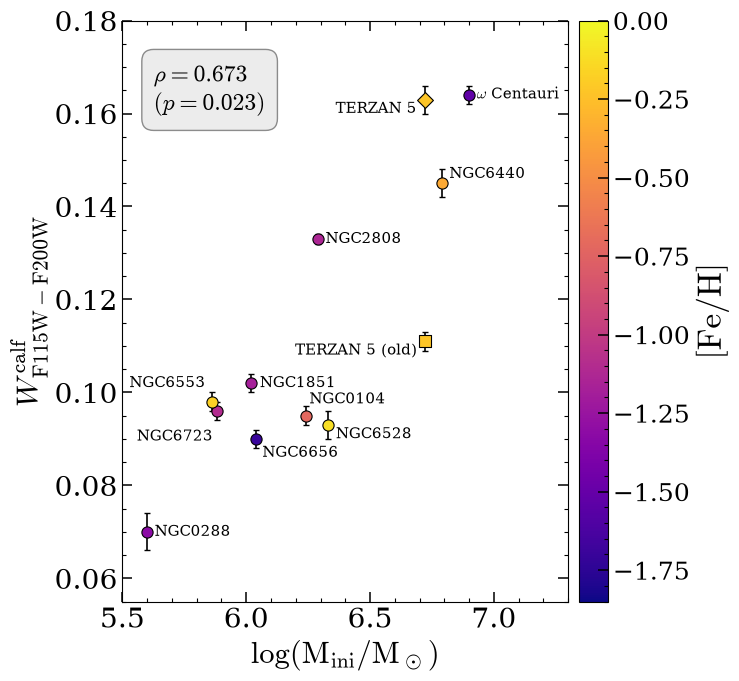} 
    \end{minipage}
    \caption{Relationship between the MS broadening values and the present-day and initial GC masses \citep[from][]{baumgardt2018a}. \emph{Top panels}: $W_{F115W-F200W}^{\rm thigh}$ (left) and $W_{F115W-F200W}^{\rm calf}$ (right) plotted against the present-day cluster mass, $\log(M/M_\odot)$. \emph{Bottom panels}: the same broadening measurements plotted as a function of the initial cluster mass, $\log(M_{\rm ini}/M_\odot)$. In all panels, the points are colour-coded by metallicity $\rm [Fe/H]$ \citep[from][]{harris2010a}. The Spearman correlation parameters $\rho$ and $p$-value (calculated using only the `old' component for Terzan 5) are reported inside the grey boxes. For Terzan 5, the diamond marks the total broadening spanning both the metal-rich and metal-poor sequences, while the square denotes the value computed accounting for the old population only.}
    \label{fig:WvsM}
\end{figure*}

As shown in Fig.\,\ref{fig:WvsM}, the MS broadening above and below the knee positively correlates with the present-day cluster mass \citep[from][]{baumgardt2018a}, with values of the Spearman rank correlation coefficients, $\rho \sim 0.60$ and 0.65, respectively. We also tested the correlation against the initial cluster mass \citep[$\log(M_{\rm ini}/{\rm M}_\odot)$, from][]{baumgardt2018a} and found a 
 strong positive trend, yielding $\rho = 0.809$ ($p = 0.003$) for $W^{\rm thigh}_{\rm F115W-F200W}$ and $\rho = 0.673$ with $p = 0.023$ for $W^{\rm calf}_{\rm F115W-F200W}$.
Overall, this result corroborates the evidence that the complexity of the multiple-population phenomenon increases with cluster mass.

Notably, the old population of Terzan\,5 (filled squares in Fig.\,\ref{fig:WvsM}) follows the same trend as the other GCs. This result further supports the similarity between the old population of the typical GCs and this stellar system, which is often regarded as a bulge fragment rather than a genuine GC.

We also observe a significant cluster-to-cluster scatter, with GCs having similar masses showing different values for the MS width. This phenomenon is more evident in the left panel of Fig.\,\ref{fig:WvsM}, where the four studied Bulge GCs, NGC\,6440, NGC\,6528, NGC\,6553, and Terzan\,5, exhibit larger values of $W^{\rm thigh}_{F115W-F200W}$ than the bulk of GCs with similar masses. 
To investigate the physical origin of the observed scatter, we considered pairs of BaSTI isochrones spanning a range of iron abundances, from [Fe/H] = $-2.5$ to solar metallicity, and adopting two different helium mass fractions ($Y \sim 0.25$ and 0.30). We find no evidence for an increase in the F115W$-$F200W colour separation between isochrones with different helium contents at metallicities above [Fe/H] $\sim -0.5$ compared to their more metal-poor counterparts. This suggests that metallicity is not the main driver of the observed scatter. Although the small number of GCs in our sample prevents us from drawing firm conclusions, our results tentatively suggest a possible connection between the MS width and the formation and evolutionary environment of the host clusters.

\renewcommand{\arraystretch}{2.0}
\begin{table*}
    \centering
    \caption{MS knee parameters and MS broadening measurements for the studied globular clusters. The columns report the cluster name, %the $m_{\rm F115W} -m_{\rm F200W}$ colour and the $m_{\rm F200W}$ magnitude of the MS knee with their respective uncertainties, 
    and the derived broadening values for $W_{\rm F115W-F200W}^{\rm thigh}$ and $W_{\rm F115W-F200W}^{\rm calf}$. For comparison, the rightmost column lists the $\rm [O/Fe]$ values taken from the literature along with their corresponding references. 
    $^{\rm (a)}$ This value was determined using individual $\rm [O/H] - [Fe/H]$ measurements reported for RGB stars, sorted to adopt the 10$^{\rm th}$-90$^{\rm th}$ percentile range as an estimate of the $\rm [O/Fe]$ value. 
    $^{\rm (1)}$ From \citet{dondoglio2025a}. 
    $^{\rm (2)}$ From \citet{munoz2017a}. 
    $^{\rm (3)}$ From \citet{munoz2018a}. 
    $^{\rm (4)}$ From \citet{bartolomei2026a}. 
    $^{\rm (5)}$ From \citet{arringada2016a}.}
    \label{tab:broadening}
    \begin{tabular}{cccc}
    \hline
    Cluster %& $m_{\rm F115W-F200W}^{\rm MS \; Knee}$ & $m_{\rm F200W}^{\rm MS \; Knee}$ 
    & $W_{\rm F115W-F200W}^{\rm thigh}$ & $W_{\rm F115W-F200W}^{\rm calf}$ & $W_{\rm [O/Fe]}^{\rm Literature}$ \\
    \hline
      NGC\;104  & %$0.917\pm0.001$  & $18.507\pm0.014$ & 
      $0.067\pm0.002$ & $0.095\pm0.002$ & $0.35\pm 0.03^{\rm (1)}$ \\
      NGC\;288  & %$0.872\pm0.002$ & $20.258\pm0.043$& 
      $0.050\pm0.004$ & $0.070\pm0.004$ & $0.41\pm 0.07^{\rm (1)}$ \\
      NGC\,1851 & %$0.878\pm0.001$& $20.879\pm0.020$ & 
      $0.052\pm 0.003$ & $0.102\pm0.002$ & $0.50\pm 0.06^{\rm (1)}$  \\
      NGC\,2808 & %$0.973\pm0.001$ & $20.712\pm0.037$ & 
      $0.166\pm0.003$ & $0.133\pm0.001$ & $0.81\pm 0.12^{\rm (1)}$ \\
      NGC\,5139 & %$0.921\pm0.001$ & $19.573\pm0.016$ & 
      $0.141\pm0.001$ & $0.164\pm 0.002$ & $0.78\pm0.04^{\rm (1)}$\\
      NGC\,6440 & %$1.586\pm0.001$ & $20.413\pm0.009$ & 
      $0.121\pm0.002$ & $0.145\pm0.003$ & $0.52\pm0.05^{\rm (2)}$ \\
      NGC\,6528 & %$1.252\pm0.001$ & $19.873\pm0.011$ & 
      $0.099\pm0.002$ & $0.093\pm0.003$ & $0.07\pm0.05^{\rm (3)}$ \\
      NGC\,6553 & %$1.334\pm0.001$ & $19.043\pm0.020$ & 
      $0.087\pm 0.002$ & $0.098\pm0.002$ & $0.117\pm 0.013^{\rm (a)(4)}$\\
      NGC\,6656 & %$1.014\pm0.005$ & $18.492\pm0.025$ & 
      $0.064\pm0.002$ & $0.090\pm0.002$ & $0.47\pm0.02^{\rm (1)}$\\
      NGC\,6723 & %$0.911\pm0.001$ & $19.889\pm0.019$ & 
      $0.059\pm 0.002$ & $0.096\pm0.002$ & $0.29\pm0.18^{\rm (5)}$\\
      TERZAN\,5 & %$2.062\pm0.002$ & $20.187\pm0.022$ & 
      $0.186\pm0.003$ & $0.163\pm0.003$ & ---  \\
      TERZAN\,5 (old) & %$2.058\pm0.003$ & $20.204\pm0.019$ & 
      $0.117\pm 0.001$ & $0.111\pm0.002$ & --- \\
    \hline
    \end{tabular}
\end{table*}

\begin{figure}
    \centering
    \includegraphics[height=0.8\linewidth]{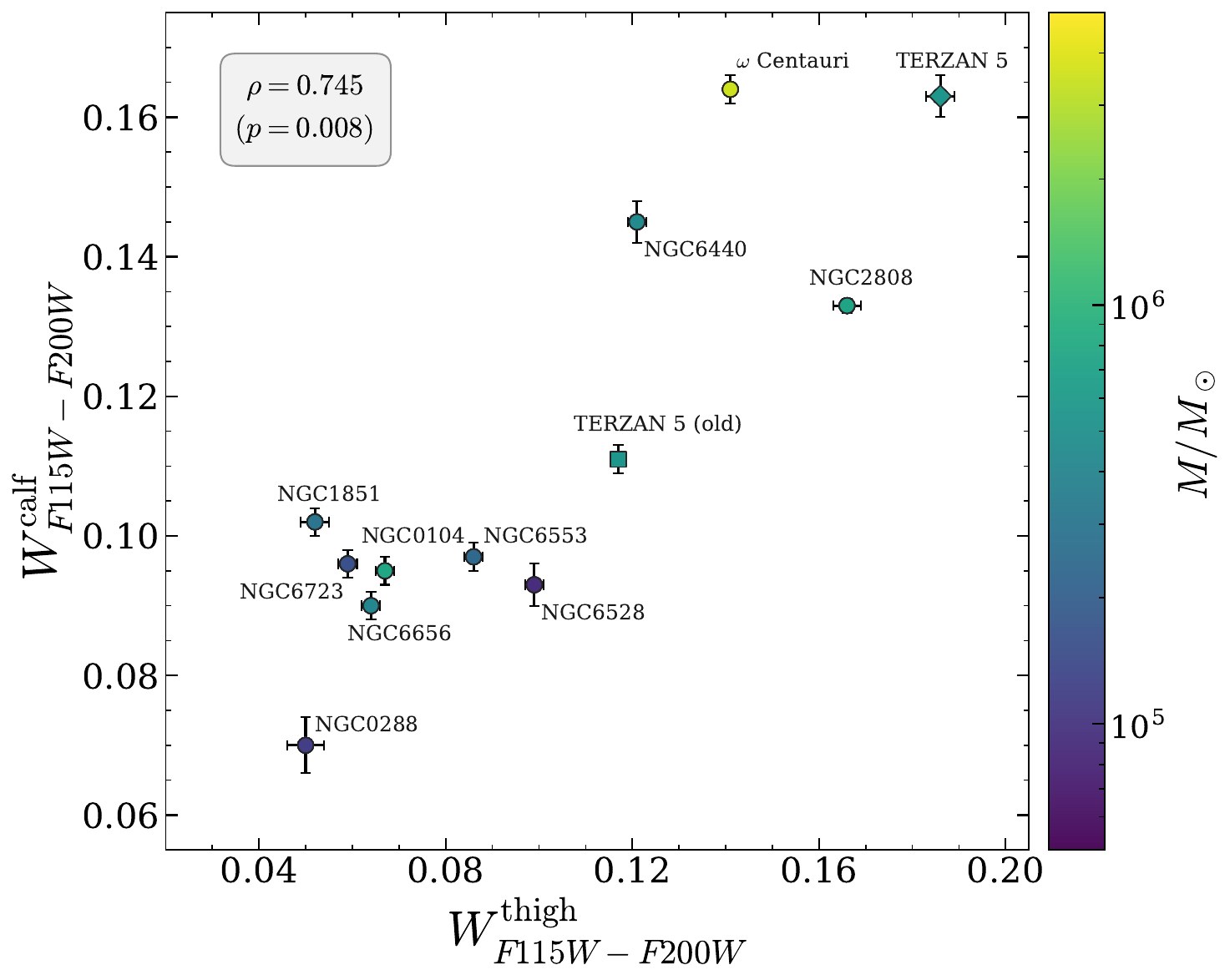}
    \caption{Comparison between $W_{\rm F115W-F200W}^{\rm thigh}$ and $W_{\rm F115W-F200W}^{\rm calf}$. The points represent the measured values, colour-coded by the total mass of the GC ($M/M_\odot$). The Spearman correlation coefficient (calculated using only the `old' component for Terzan 5) and the corresponding $p$-value are displayed in the top-left box, indicating a positive statistically significant correlation.}
    \label{fig:wthigh_wcalf}
\end{figure}

As a further test, we compared the derived broadening measurements, $W_{\rm F115W-F200W}^{\rm thigh}$ and $W_{\rm F115W-F200W}^{\rm calf}$, against each other (Fig. \ref{fig:wthigh_wcalf}). The reason for this is to investigate the observational link between helium-driven broadening ($W_{\rm F115W-F200W}^{\rm thigh}$) and oxygen-driven broadening ($W_{\rm F115W-F200W}^{\rm calf}$), testing whether their abundances scale proportionally to each other, as confirmed by the Spearman correlation coefficient reported in Fig. \ref{fig:wthigh_wcalf}.

Despite the limited number of stars available at $m_{\rm F200W}^{\rm calf}$ in the peripheral NIRISS field, the measurements of $W_{\rm F115W-F200W}^{\rm calf}$ remain compatible with NIRCam results within $3\sigma$.

\section{Further Insights into \texorpdfstring{$\omega$}{omega} Centauri} \label{sec:wCen}
Beyond characterising the multiple stellar populations of $\omega$\,Centauri, the exquisite photometric precision of NIRCam and NIRISS datasets offers opportunities to investigate additional aspects of the cluster's stellar and dynamical properties. These include exploring the population membership of stars with peculiar dynamical properties, as well as searching for subtle features in the CMD associated with stellar structure and evolution. In the following, we focus on two particularly interesting examples: the recently identified high-velocity stars in the cluster's central region, whose motions have been proposed as possible evidence for a central intermediate-mass black hole \citep[IMBH;][]{haberle2024a}, and the M-dwarf gap \citep[or Jao gap;][]{jao2018a}, associated with the transition from partially to fully convective stellar interiors.

\subsection{Multiple stellar populations and high-velocity stars}

\cite{haberle2024a} identified seven fast-moving stars within the central $3''$ ($\sim 0.08$\,pc) of $\omega$\,Centauri using high-precision proper motions measured from multi-epoch {\it HST} observations. The measured plane-of-sky velocities of these stars exceed the expected escape velocity of the cluster in the absence of a central massive black hole. The authors interpreted these observations as evidence for a possible IMBH, estimating a lower mass limit of approximately $8.2\times10^3\,M_\odot$ for the putative central object \citep{haberle2024a}.

\begin{figure}
    \centering
    \includegraphics[height=\linewidth]{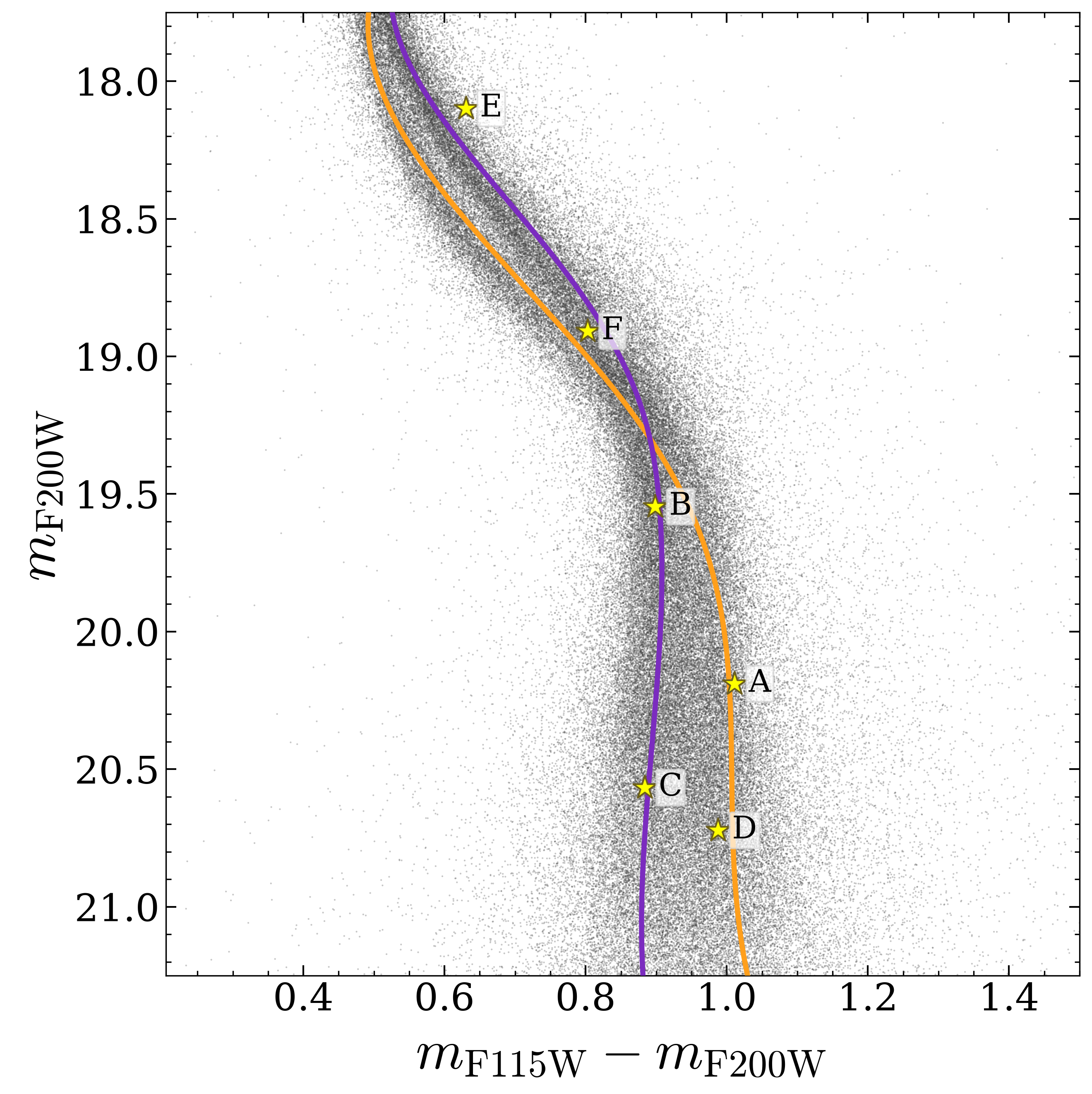}
    \caption{NIRCam CMD of $\omega$\,Centauri. The fiducial lines trace stars with extreme helium and oxygen abundances (orange) and stars with standard chemical abundances (purple). The fast-moving stars identified by \protect\cite{haberle2024a} are marked with yellow star symbols and labelled A--F, whereas star G is omitted because it does not meet our photometric quality flags.}
    \label{fig:highvel}
\end{figure}

In Figure\,\ref{fig:highvel}, we mark the positions of the fast-moving stars discovered by H{\"a}berle and collaborators in the NIRCam CMD. Following \cite{haberle2024a}, we identify these stars with capital letters A-F and mark them with star symbols. We excluded star G from the analysis because of the lower quality of its NIRCam photometry, possibly resulting from its proximity to a bright star and the associated diffraction spikes.

The exquisite photometric precision of the NIRCam CMD presented in this paper allows us to identify multiple stellar populations along the MS of $\omega$\,Centauri, providing an opportunity to investigate the association of fast-moving stars with these populations.
In particular, the CMD in Figure\,\ref{fig:highvel} allows us to clearly distinguish the bulk of the extreme 2P stars, characterised by high helium and low oxygen abundances, from the remaining stars. These two groups are traced by the orange and purple fiducial lines, respectively.

To derive these fiducial lines, we divided the CMD into bins of F200W magnitude and fitted the colour distribution in each bin with a function consisting of the sum of two Gaussian components. The centres of the two Gaussians were then associated with the mean F200W magnitude of the corresponding bins. We subsequently smoothed and linearly interpolated these points to obtain the fiducial lines, accounting for the fact that helium-rich and helium-poor stars populate the blue and red MSs, respectively, above the MS knee \citep{anderson1997a, bedin2004a, norris2004a, piotto2005a, king2012a}, but reverse their relative colour ordering at the MS knee \citep{milone2017b, ziliotto2026a}.

We find that stars B and C lie close to the helium-poor fiducial line, while star E is slightly redder than the helium-poor fiducial line. In contrast, stars A and D are clearly associated with the helium-rich population. The classification of star F is less certain, as it lies approximately halfway between the two fiducial lines.

In summary, the fast-moving stars populate both the helium-rich and helium-poor sequences, suggesting that they are not exclusively associated with either population. If their high velocities are linked to the presence of a central IMBH, this distribution is consistent with a dynamical mechanism affecting stars from both populations.

\subsection{The M-dwarf, 'Jao' gap}
The transition from partially to fully convective interiors in low-mass stars is associated with an instability that produces a localised underdensity along the lower MS, known as the M-dwarf gap or Jao gap \citep{jao2018a}. Although the underlying convective instability had been predicted by theoretical models \citep{dantona1982a, vansaders2012a}, the corresponding feature was first identified observationally in the CMD  of nearby field stars only recently, using {\it Gaia} data \citep{jao2018a}. Theoretical studies have linked this feature to the production and mixing of $^3$He during the transition to full convection \citep[see also][]{macdonald2018a, baraffe2018a, feiden2021a}. More recently, the Jao gap has been identified in the CMDs of stellar clusters, including the open cluster NGC\,2158 from {\it HST} photometry \citep{marchuk2026a} and the GCs 47\,Tucanae, NGC\,2808, and NGC\,6397 using {\it JWST} and {\it Euclid} observations \citep[Paper\,I, ][]{griggio2026a, libralato2026a}.

\begin{figure*}
    \centering
    \includegraphics[height=.60\linewidth]{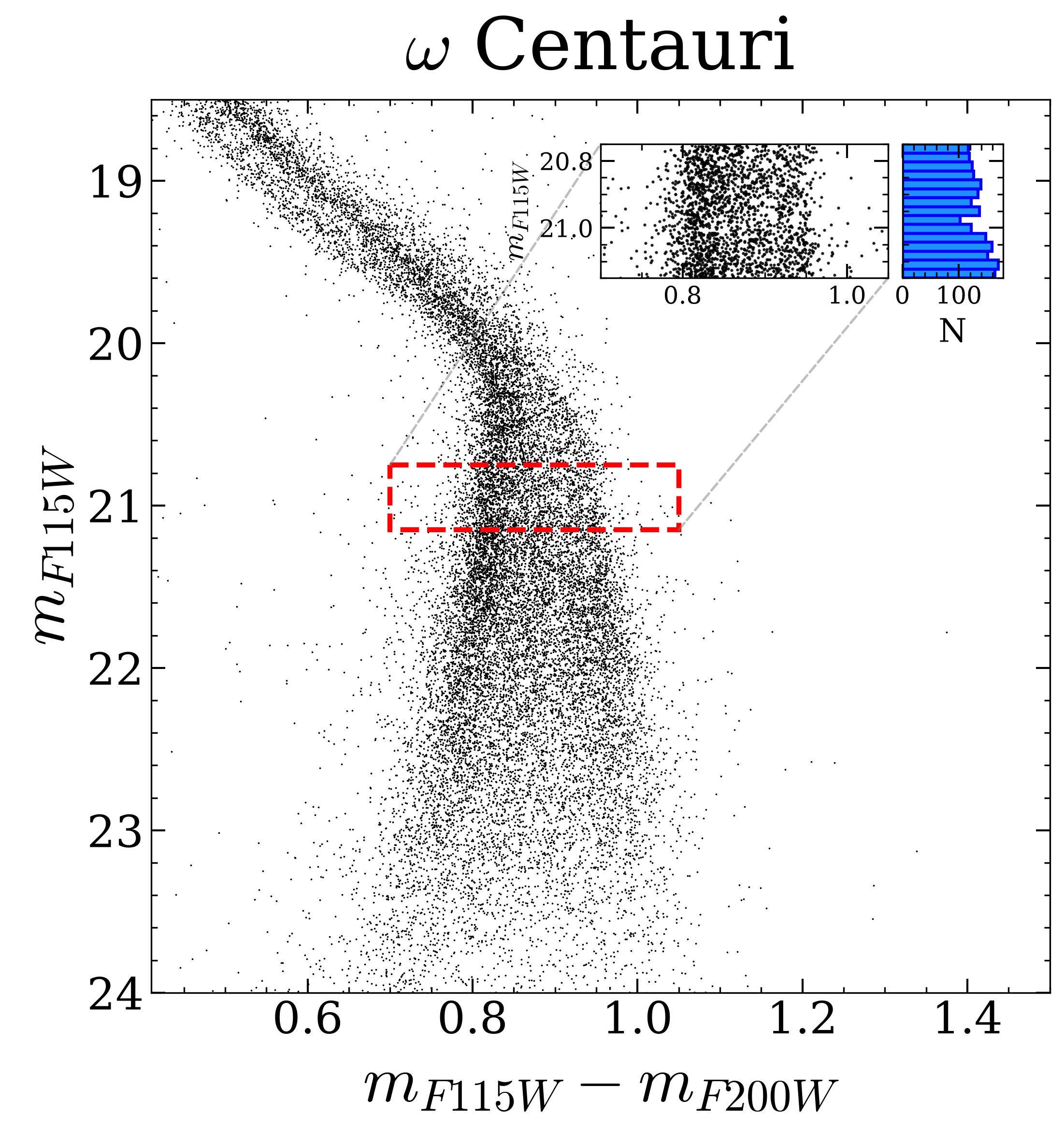}   
    \includegraphics[height=.57\linewidth]{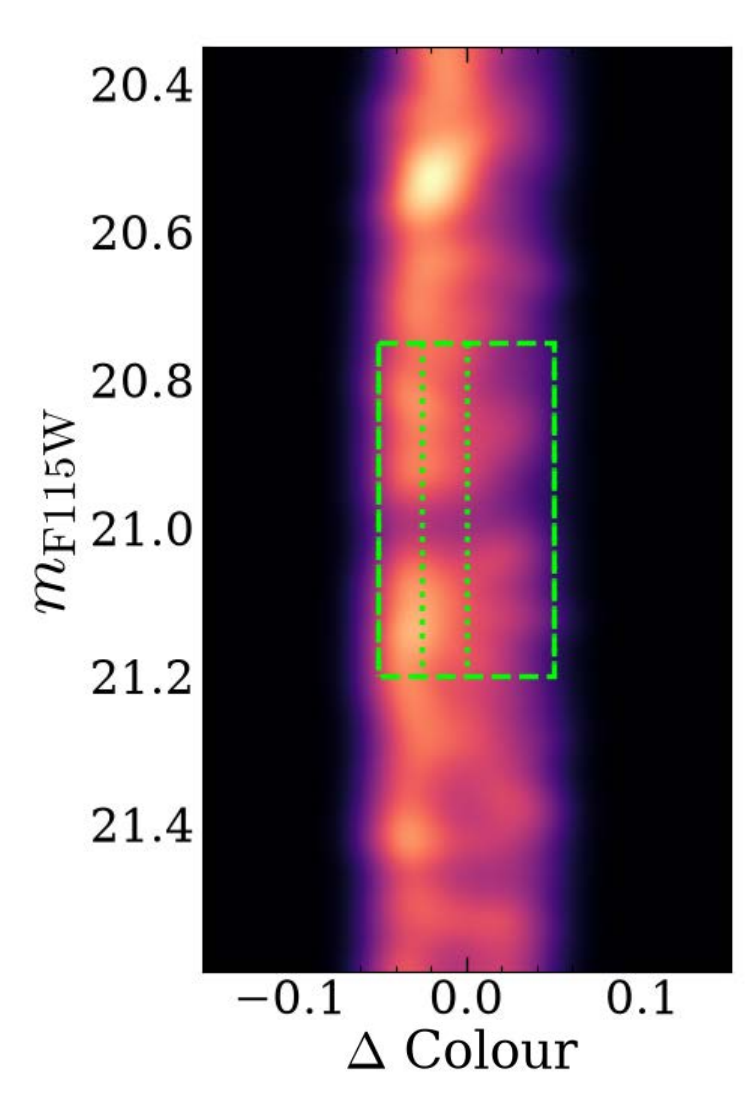}
    \caption{Detection of the Jao gap in the CMD of $\omega$\,Centauri from NIRISS photometry. \emph{Left panel}: CMD highlighting the MS region. The red dashed rectangle delimits the target zone surrounding the Jao gap, with the upper-right inset showing a zoomed-in view of the region alongside the corresponding 1D stellar density ($N$) histogram. \emph{Right panel}: 2D Hess map of the verticalised MS with respect to the fiducial line. The lime dashed box encloses the analysed region, vertically binned by dotted lines into distinct slices. }
    \label{fig:wCenNIRISS}
\end{figure*}

A visual inspection of the NIRISS CMD of $\omega$\,Centauri, shown in Figure \,\ref{fig:wCenNIRISS}, reveals a colour discontinuity at $m_{\rm F115W}\sim21$, which we identify as a possible signature of the Jao gap and highlight in the inset, where we also show that the corresponding luminosity function (LF) exhibits a minimum\footnote{This feature is not readily discernible in the NIRCam CMD of the cluster's central region discussed in the previous subsection. This difference likely reflects the distinct observational conditions and spatial coverage of the two datasets: the lower stellar crowding and reduced background contamination in the outer region sampled by NIRISS provide particularly favourable conditions for detecting subtle features in the stellar distribution, such as the Jao gap.}. 
To investigate this feature, we first derived the MS fiducial line and verticalised the CMD by subtracting, from the colour of each star, the colour of the fiducial line at the same F115W magnitude.
The discontinuity is clearly visible in the right panel of Figure \,\ref{fig:wCenNIRISS}, which shows the Hess diagram of the verticalised CMD in the region around the gap.

To detect this feature, we applied a novel method based on multi-scale $k$-nearest neighbours \citep[$k$NN;][]{cover1967a} using random reference points (see Appendix \ref{app:MdwarfGap} for details). Because this approach measures distances from random points to the observed stars, a local deficit in stellar density manifests as an excess (`bump') in the distance distribution. Using this method, we identify a prominent bump at $m_{\rm F115W}\sim20.98$ mag, which we associate with the Jao gap. Comparison with BaSTI isochrones \citep{pietrinferni2021a}, adopting $\rm [Fe/H]=-1.8$, $\rm [\alpha/Fe]=+0.4$, and $Y=0.247$, places the gap at a stellar mass of $\sim0.38\,M_\odot$, similar to the value that we estimate for the Jao gap in 47\,Tucanae and NGC\,2808 in Paper I.

To explore the dependence of the Jao gap luminosity in the $m_{\rm F115W}$ band on the $m_{\rm F115W}-m_{\rm F200W}$ colour, we divide the verticalized CMD into three vertical slices (dotted lines in Fig.\,\ref{fig:wCenNIRISS}). We find that the bluest and middle slices, populated by O-rich and O-intermediate stars, respectively, exhibit the Jao gap at comparable $m_{\rm F115W}$ magnitudes. In contrast, the gap appears at brighter magnitudes in the reddest slice, which is populated by O-poor stars. 

\section{Radial distributions of multiple stellar populations in NGC 2808}\label{sec:RD}
The dataset presented in this work and in Paper I, complemented by available literature data, provides an opportunity to investigate the radial distributions of multiple stellar populations in GCs. The present-day spatial distributions of these populations, along with their internal kinematics, may retain information on their initial spatial and dynamic configurations, thereby providing important constraints on the formation and early dynamical evolution of GCs.
 
In this section, we investigate the radial distributions of the stellar populations in NGC\,2808, whose internal kinematics were analysed in Paper\,II.
This analysis also serves to introduce the methodology that will be adopted throughout our survey to investigate the radial distributions of multiple populations in GCs.
NGC\,2808 is one of the most extreme and extensively studied Type\,I GCs in terms of its multiple-population complexity \citep{dantona2005a, piotto2007a, milone2012a, marino2014a, carretta2015a, carlos2023a}. The ChM analysis by \citet{milone2015a} revealed that its 2P is composed of three main sub-populations, characterised by different light-element abundances, which are labelled 2P$_{A}$, 2P$_{B}$, and 2P$_{C}$ in Paper\,II and historically labelled C, D, and E. Furthermore, NGC\,2808 exhibits an extended 1P sequence in the ChM, comprising two main stellar groups with similar light-element abundances but different metallicities \citep{milone2015a, legnardi2022a}.

To derive the radial distributions of the four main stellar populations in NGC\,2808, we combined photometric diagrams obtained in different radial regions of the cluster. Specifically, we used:

\begin{itemize}
\item The $m_{\rm F115W}$ versus $m_{\rm F115W}-m_{\rm F200W}$ CMD presented in this paper, to disentangle 1P and 2P$_{\rm A}$ stars fainter than the MS knee, at radial distances of $\sim$7.5--9.5 arcmin from the cluster centre.

\item The $\Delta_{\rm F115W,F200W}$ versus $\Delta_{\rm F277W,F444W}$ ChM presented in Paper\,I to identify the four stellar populations below the MS knee, at radial distances of $\sim$4--6 arcmin. In the same radial region, we also used the $m_{\rm F115W}$ versus $m_{\rm F115W}-m_{\rm F200W}$ CMD to identify the 2P$_{\rm B}$ and 2P$_{\rm C}$ populations, which correspond to the middle and blue main-sequence branches, respectively.

\item The $\Delta_{C\,{\rm F275W,F336W,F438W}}$ versus $\Delta_{\rm F275W,F814W}$ ChMs of RGB stars, based on {\it HST} photometry from \citet{milone2017a} and Paper\,II, to identify the four stellar populations within $\sim$4 arcmin from the cluster centre.

\item The $\Delta_{C\,U,B,I}$ versus $\Delta_{B,I}$ ChM of RGB stars presented by \citet{jang2022a, jang2025a}, based on ground-based photometry, to determine the fraction of 1P RGB stars. We considered only stars without available {\it HST} photometry to avoid duplicating the information provided by the space-based datasets.

\item The fractions of middle-MS and blue-MS stars, corresponding to the 2P$_{\rm B}$ and 2P$_{\rm C}$ populations, respectively, derived by \citet{simioni2016a} from the $m_{\rm F814W}$ versus $m_{\rm F475W}-m_{\rm F814W}$ CMD, over the radial range $\sim$2--6 arcmin.

\end{itemize}

To estimate the relative fractions of stars belonging to the different MS branches in the $m_{\rm F115W}$ versus $m_{\rm F115W}-m_{\rm F200W}$ CMD, we adopted the iterative procedure described in detail by \citet{milone2012c} and \citet{simioni2016a}. Briefly, we divided the CMD into distinct regions, each containing the bulk of the stars belonging to a given population or combination of populations\footnote{Above the MS knee, the regions host the bulk of 2P$_{\rm B}$ and 2P$_{\rm C}$ stars, which define the middle and blue MS branches, respectively, and of red-MS stars, which comprise both 1P and 2P$_{\rm A}$ stars. Therefore, the upper MS does not allow us to distinguish between the 1P and 2P$_{\rm A}$ populations. Below the MS knee, instead, the 1P and 2P$_{\rm A}$ sequences are clearly separated, whereas the 2P$_{\rm B}$ and 2P$_{\rm C}$ sequences are nearly superimposed and cannot be reliably distinguished. We therefore used three regions below the MS knee, containing the bulk of 1P, 2P$_{\rm A}$, and combined 2P$_{\rm B}$+2P$_{\rm C}$ stars, respectively. We used artificial-star (AS) tests to estimate, for each population, the fraction of stars scattered into each CMD region as a consequence of photometric errors.}.

We estimated the population ratios from the ChMs obtained from both {\it HST} and {\it JWST} photometry by adopting the same general approach, extended to ChMs by \citet{zennaro2019a}. Briefly, we identified four regions in the ChMs, centred on the mean positions of the 1P, 2P$_{\rm A}$, 2P$_{\rm B}$, and 2P$_{\rm C}$ populations. Owing to observational uncertainties, each region contains stars belonging to all four populations. We therefore used extensive AS tests to estimate, for each population, the fraction of its stars expected to fall within each region. These fractions were then used to correct for mutual contamination among the four populations and derive their intrinsic relative numbers.

\begin{figure*}
    \centering
    \includegraphics[height=.28\linewidth]{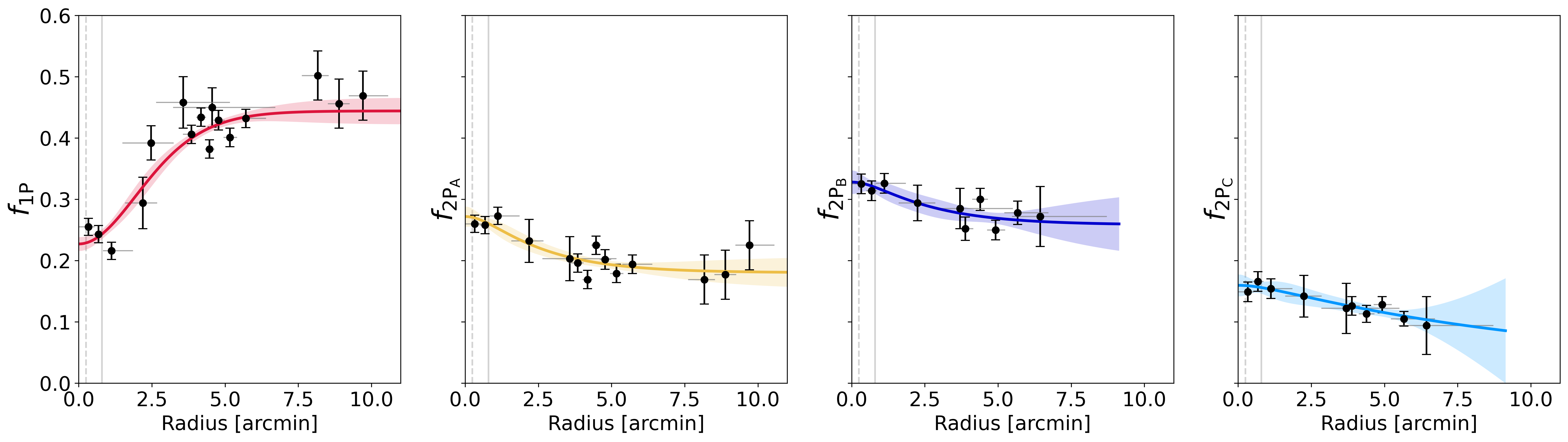}
    \caption{Radial distributions of the four stellar populations in NGC\,2808. The panels show the observed radial fractions of 1P stars (red) and the three groups of 2P stars (2Pa, yellow, 2Pb, dark blue, and 2Pc, light blue) as a function of projected distance from the cluster centre. The black circles represent the measured population fractions, with their associated uncertainties, while the horizontal grey segments indicate the radial intervals covered by the corresponding measurements. The solid coloured curves show the best-fitting parametric profiles. The shaded regions indicate the corresponding $1\sigma$ uncertainties, propagated from the covariance matrices of the fits. The vertical dashed and continuous lines mark the core and half-light radius, respectively. The radial profiles of 2Pb and 2Pc stars do not extend to the outermost radii because these sub-populations cannot be separated in the NIRISS data.}
\label{fig:radial_profile1}
\end{figure*}

The resulting fractions of stars in each population, normalized to the total number of stars, are plotted as a function of radial distance from the cluster centre in Fig.\,\ref{fig:radial_profile1}. The radial distributions indicate that the 2P$_{\rm A}$, 2P$_{\rm B}$, and 2P$_{\rm C}$ populations are more centrally concentrated than the 1P population, whose relative fraction increases towards the cluster outskirts.

We further analysed the radial distributions of the four stellar populations by fitting their observed radial fractions with parametric functions. The radial profiles were described using the functional form

\begin{equation}
    f_{\rm 2P}(R) = C + A\exp\left[-\frac{\sqrt{R^2+R_{\rm c}^2}-R_{\rm c}}{R_{\rm e}}\right],
\end{equation}

where $C$ represents the asymptotic fraction at large radii, $A$ determines the central enhancement, $R_{\rm c}$ is a characteristic radial scale, and $R_{\rm e}$ controls the radial extent of the population gradient. For the 1P, the complementary function was adopted,

\begin{equation}
    f_{\rm 1P}(R) = 1-C-A\exp\left[-\frac{\sqrt{R^2+R_{\rm c}^2}-R_{\rm c}}{R_{\rm e}}\right],
\end{equation}

so that its fraction increases with radius as the 2P fraction decreases.

The four profiles were fitted independently using a weighted nonlinear least-squares procedure, implemented with the \texttt{curve\_fit} routine from \texttt{SciPy} \citep{scipy}. The observational uncertainties on the population fractions were used as weights, and parameter uncertainties were estimated from the covariance matrix of the fits.

\begin{figure*}
    \centering    
    \includegraphics[height=.28\linewidth]{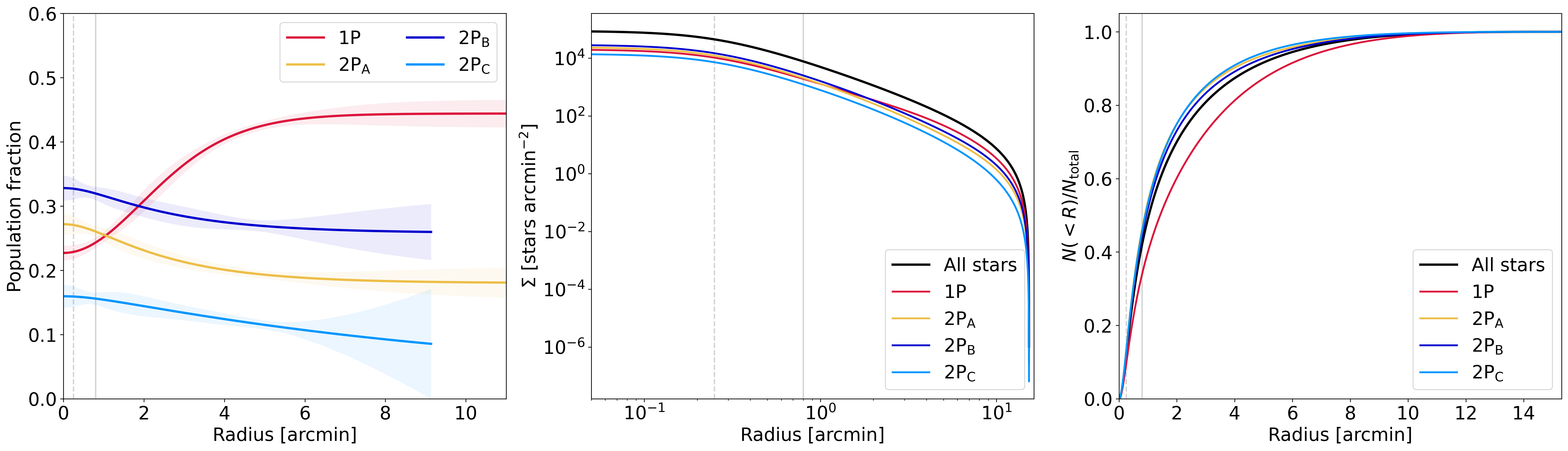}
    \caption{Surface-density and cumulative radial distributions of the stellar populations in NGC 2808. \emph{Left panel}: Best-fitting radial population fractions from Figure\,\ref{fig:radial_profile1}.
    \emph{Middle panel}:
    adopted total surface-density profile (black curve), described by an empirical King model, and the corresponding surface-density profiles of the four stellar populations (coloured curves). 
    \emph{Right panel}: normalised cumulative number distributions of the individual populations (coloured curves) and of the entire stellar system (black curve). The core and half-light radii are marked with dotted and continuous lines, respectively.
    }
\label{fig:radial_profile2}
\end{figure*}

The best-fitting functions are shown in Fig.\,\ref{fig:radial_profile1}, while a direct comparison of the four radial profiles is presented in the left panel of Fig.\,\ref{fig:radial_profile2}. We find that the three 2P populations exhibit similar radial trends: their relative fractions reach maximum values of $\sim$0.27, 0.33, and 0.16, respectively, and decrease by $\sim$25-35\% towards the outermost region covered by our observations. The 1P population displays the opposite behaviour, with its relative fraction increasing from $\sim$0.23 in the cluster centre to $\sim$0.44 in the outskirts.

To investigate the spatial distributions of the individual populations, we combined the fitted radial fractions with an empirical King surface-density profile describing the overall stellar distribution of the cluster \citep{king1962a}. The King profile was specified by its core radius, $R_{\rm c,King}$, and concentration parameter, $c=\log_{10}(R_{\rm t}/R_{\rm c,King})$, where $R_{\rm t}$ is the tidal radius \citep[from][]{baumgardt2018a}. Its normalisation was determined by requiring the integral of the surface-density profile over the cluster area to reproduce the adopted total number of stars within the tidal radius.

The four independently fitted population fractions were evaluated on a common radial interval extending from the cluster centre to the King tidal radius. Since the individual fits were performed independently, their predicted fractions were normalised at each radius so that their sum was unity. The surface-density profile of each population was then obtained by multiplying its normalised fractional contribution by the total King surface-density profile and shown in the middle panel of Fig.\,\ref{fig:radial_profile2}.

Finally, we calculated the cumulative radial number distributions by integrating the corresponding surface-density profiles over the projected cluster area,

\begin{equation}
    N_i(<R)=2\pi\int_0^R \Sigma_i(r)\,r\,{\rm d}r,
\end{equation}

where $\Sigma_i(r)$ is the surface density of population $i$. The cumulative distributions were normalised to their respective total population numbers, allowing a direct comparison of the radial distributions of the different populations independently of their relative global abundances.

Results are shown in the right panel of Fig.\,\ref{fig:radial_profile2} and confirm the previous conclusion that the three groups of 2P stars share similar radial distributions and are centrally concentrated, at odds with 1P stars.

\section{Summary and discussion} \label{sec:conclusions}
We have presented the results from JWST/NIRISS observations of stars in the GCs NGC\,288, NGC\,1851, NGC\,2808, NGC\,6553, NGC\,6656, and NGC\,6723
as part of the Survey of GCs with JWST (Paper\,I). In addition, we analyse NIRCam and NIRISS images of $\omega$\,Centauri.

The new photometric and astrometric catalogues, combined with the results obtained with NIRCam and presented in Paper\,I, provide an opportunity to investigate a broad range of topics, including the properties of multiple stellar populations in GCs, their internal kinematics, binary populations, stellar mass functions, and the background stellar populations.

In addition to presenting the photometric and astrometric data, we highlight some of the most immediately apparent scientific results emerging from these new observations. By combining the new photometric catalogues with the results presented in Paper\,I, we have provided new insights on the characterisation of multiple populations.

\begin{itemize}
\item The maximum width of the MS measured above the MS knee, $W_{F115W-F200W}^{\rm thigh}$, is strongly dependent on the internal helium variations, as inferred from our analysis of isochrones accounting for the chemical compositions of multiple populations in GCs. We find a positive correlation between $W_{F115W-F200W}^{\rm thigh}$ and cluster mass (Spearman's rank correlation coefficient $\rho = 0.60$). This result supports the conclusion that the complexity of multiple populations is primarily associated with the mass of the host GC \citep[e.g.][]{milone2017a, lagioia2019a}.

We note, however, a substantial scatter in this relation, with clusters of similar mass exhibiting different values of $W_{F115W-F200W}^{\rm thigh}$. The pair of twin GCs NGC\,6528 and NGC\,6553 provides a particularly striking example. Moreover, the four bulge GCs NGC\,6528, NGC\,6553, NGC\,6440, and Terzan\,5 exhibit broader MSs than other GCs of similar mass. Since BaSTI isochrones do not predict a comparable increase in MS width with increasing metallicity, these findings may point to a dependence of multiple-population properties on the environment, thus corroborating similar conclusion based on RGB stars \citep[][]{zennaro2019a, milone2020a, parmentier2024a, lardo2026a}.
Intriguingly, we notice that the difference between bulge GCs and other GCs disappears when initial masses are used. This behaviour suggests that the intrinsic MS broadening is primarily set by the initial mass of the cluster, while the larger scatter observed against the present-day mass reflects differential mass loss, particularly affecting clusters orbiting closer to the Galactic centre, which experience stronger tidal stripping.

We also find a positive correlation between cluster mass and the MS width measured 0.8 mag below the MS knee in the F200W band, $W_{F115W-F200W}^{\rm calf}$ (Spearman's rank correlation coefficient $\rho = 0.65$). This result is consistent with the findings of \citet{dondoglio2022a}, who investigated nine GCs using HST photometry in the F110W and F160W bands. We further compare $W_{F115W-F200W}^{\rm calf}$ with the internal oxygen variations inferred from spectroscopic studies of RGB stars in the literature. The positive correlation between these quantities supports previous conclusions that oxygen variations associated with multiple populations are responsible for the observed MS broadening among low-mass stars \citep{milone2012a, milone2026a, dotter2015a, marino2024a, marino2024b}. Furthermore, we find that, at a given value of $W_{F115W-F200W}^{\rm calf}$, metal-poor GCs exhibit larger internal oxygen variations than their metal-rich counterparts. This finding suggests that metallicity acts as a secondary parameter governing the MS width among low-mass stars.

\item We find that the old populations of Terzan\,5 follow the same relations between cluster mass and both $W_{F115W-F200W}^{\rm thigh}$ and $W_{F115W-F200W}^{\rm calf}$ as the other GCs in our sample.
 This finding, together with the evidence for a split MS consistent with two stellar populations with different helium abundances (Paper I), is particularly noteworthy given the peculiar nature of Terzan\,5, which hosts stellar populations spanning a wide range of metallicities and ages \citep{ferraro2009a, ferraro2021a, zullo2026a, milone2026a}.

The consistency of its old populations with the mass-dependent relations observed in classical GCs is interesting in the context of the two alternative formation scenarios proposed in the literature. In the framework suggested by \citet{ferraro2009a,ferraro2021a}, Terzan\,5 is interpreted as a surviving fragment of a primordial bulge building block, where intense star formation and chemical enrichment may have occurred over extended periods. Our results suggest that the mechanisms responsible for the chemical variations associated with multiple populations may operate similarly in classical GCs and in more massive systems that contributed to the assembly of the Galactic bulge. If this scenario applies to other primordial bulge building blocks, their stellar populations may also have developed helium and oxygen variations similar to those observed in GCs. Consequently, a fraction of the Galactic bulge stars originating from such systems might retain chemical signatures associated with multiple populations, potentially contributing to the population of 2P-like stars observed in the bulge \citep{schiavon2017a}.

Alternatively, our findings are naturally accommodated within the scenario in which the old component of Terzan\,5 represents a genuine GC that subsequently experienced self-enrichment, while its younger populations formed from externally accreted gas \citep{mckenzie2018a, bastian2022a}. In this framework, the fact that the old populations of Terzan\,5 follow the same mass-dependent relations as classical GCs provides further support for the interpretation that their chemical properties originated through the same processes responsible for multiple populations in ordinary GCs.

\item The NIRCam and NIRISS photometry of $\omega$\,Centauri reveals the remarkable variety of MS properties observed in the GCs studied in Paper\,I, all coexisting within a single cluster. Its $m_{\rm F200W}$ versus $m_{\rm F115W}-m_{\rm F200W}$ Hess diagram shows distinct blue and red MS components above the MS knee, which become less distinguishable below it. The reversal in their relative colour ordering reflects the different effects of helium abundance and oxygen-bearing molecular absorption on stellar colours above and below the knee. An additional broadening around the MS crossing point is consistent with the metallicity variations known to characterise $\omega$\,Centauri.

The high photometric precision of our NIRCam data also allows us to investigate the population membership of the fast-moving stars identified in the central region of $\omega$\,Centauri by \citet{haberle2024a}. By comparing their positions in the CMD with fiducial sequences representative of the extreme helium-rich and helium-poor populations, we find that the fast-moving stars are distributed across both sequences. If these high velocities are related to the presence of a central IMBH, this result suggests that the associated dynamical processes may affect stars belonging to different chemical populations in the same way.

\item Visual inspection of the NIRISS CMD of $\omega$\,Centauri reveals a gap in the stellar distribution at $m_{\rm F115W}\sim21.0$, placed at a stellar mass of $\sim 0.38\,M_\odot$. We suggest that it corresponds to the gap first identified in Gaia data and commonly known as the Jao gap \citep{jao2018a}. Since then, similar features have been reported in the open cluster NGC\,2158 \citep{marchuk2026a} and in the GCs 47\,Tucanae, NGC\,2808, and NGC\,6397 (Paper\,I; \citealt{libralato2026a,griggio2026a}). The gap in $\omega$\,Centauri is also detected across different colour slices of the CMD, indicating that it is present among stellar populations with different chemical compositions. Notably, this includes stars with different helium and oxygen abundances, as well as the chemically extreme populations that populate the red side of the lower MS.

\item We investigate the radial distributions of the four main stellar populations in NGC\,2808 by combining JWST and HST photometric datasets with available literature measurements covering different radial regions of the cluster. We find that the three 2P populations (2P$_{\rm A}$, 2P$_{\rm B}$, and 2P$_{\rm C}$) exhibit similar radial trends and are more centrally concentrated than the 1P population. The relative fractions of 2P$_{\rm A}$, 2P$_{\rm B}$, and 2P$_{\rm C}$ decrease by approximately 25--35\% from the cluster centre to the outermost regions covered by our observations, while the 1P fraction increases from $\sim$0.23 in the central regions to $\sim$0.44 in the outskirts. These results are consistent with previous findings by \citet{simioni2016a}, who showed that the middle and blue MSs (corresponding to 2P$_{\rm B}$ and 2P$_{\rm C}$, respectively) are more centrally concentrated than the red MS. However, their analysis could not disentangle 1P and 2P$_{\rm A}$ stars, which both contribute to the red MS. Our results also corroborate the findings by \citet{jang2025a}, who concluded that 1P stars are less centrally concentrated than 2P stars, although their ground-based photometry did not allow them to investigate the radial distributions of the individual 2P groups. In this context, our analysis provides the first determination of the radial distribution of 2P$_{\rm A}$, the chemically intermediate, Syrphid-like population identified in Paper\,II. This population is particularly interesting because, despite its 2P chemical composition, it shares the mildly anisotropic kinematics of 1P stars, in contrast with the strongly radially anisotropic kinematics of 2P$_{\rm B}$ and 2P$_{\rm C}$. Our finding that the syrphid-like population is more centrally concentrated than 1P stars, despite their similar kinematic properties, further highlights the dynamical complexity of multiple populations in NGC\,2808. By combining the fitted population fractions with the cluster's overall surface-density profile, we also reconstruct the individual surface-density and cumulative radial distributions, which independently confirm the similar spatial distributions of the three 2P groups and their greater central concentration relative to 1P stars.

 \end{itemize}

\section*{Acknowledgements}

This work is based on observations made with the NASA/ESA/CSA James Webb Space Telescope. The data were obtained from the Mikulski Archive for Space Telescopes at the Space Telescope Science Institute, which is operated by the Association of Universities for Research in Astronomy, Inc., under NASA contract NAS 5-03127 for JWST. These observations are associated with program GO-8960. This research was funded in part by the National Science Centre (NCN), Poland, under grant number OPUS 2021/41/B/ST9/00757. For the purpose of Open Access, the author has applied a CC-BY public copyright license to any Author Accepted Manuscript (AAM) version arising from this submission.
S. Jang acknowledges support from the National Research Foundation of Korea (NRF) funded by the Ministry of Education (RS-2025-25419519 and RS-2022-NR070872) and by the NRF grant funded by the Korean government (MSIT) (RS-2022-NR070525). Y.C. acknowledges support from the grant RYC2021-032718-I, financed
by MCIN/AEI/10.13039/501100011033 and the European Union NextGenerationEU/PRTR.

%%%%%%%%%%%%%%%%%%%%%%%%%%%%%%%%%%%%%%%%%%%%%%%%%%
\section*{Data Availability}
The data underlying this article will be shared on reasonable request to the corresponding author.



\bibliographystyle{mnras}
\bibliography{mnras.bib} % if your bibtex file is called example.bib

%%%%%%%%%%%%%%%%%%%%%%%%%%%%%%%%%%%%%%%%%%%%%%%%%%

%%%%%%%%%%%%%%%%% APPENDICES %%%%%%%%%%%%%%%%%%%%%

\clearpage 
\appendix

\section{Extragalactic sources detection} \label{app:galaxies_background}
Observing the peripheral regions of the Galactic GCs NGC\,288, NGC\,2808, and NGC\,1851 with JWST/NIRISS provides a unique high-resolution window into the background Universe. While the central regions of these globular clusters are extremely crowded, the outer fields feature a significantly lower stellar density, allowing the identification of background extragalactic sources. Thanks to the JWST's unprecedented infrared sensitivity and spatial resolution, it was also possible to detect high-redshift or heavily dust-obscured galaxies.

\subsection{Sources' identification}
The sources' detection pipeline started by running \texttt{SExtractor} \citep{bertin-arnouts1996} on the stacked images (obtained using \texttt{KS2}) in the F200W filter. The F200W band was chosen because it provides the deepest imaging with the highest signal-to-noise ratio for faint infrared sources. 

Although the observed fields contain relatively few stars, they are populated by numerous extragalactic objects, resulting in a moderately crowded overall environment. To accurately estimate the local background under the moderately crowded conditions of the observed fields, a small grid size of 32$\times$32 pixels was adopted. Indeed, employing a larger background grid would introduce a significant over-subtraction bias due to source crowding, and would minimise local background fluctuations caused by instrumental artefacts, such as the `light-sabre' effect \citep{hviding2024}.

\begin{figure}
    \centering
    \includegraphics[height=0.9\linewidth]{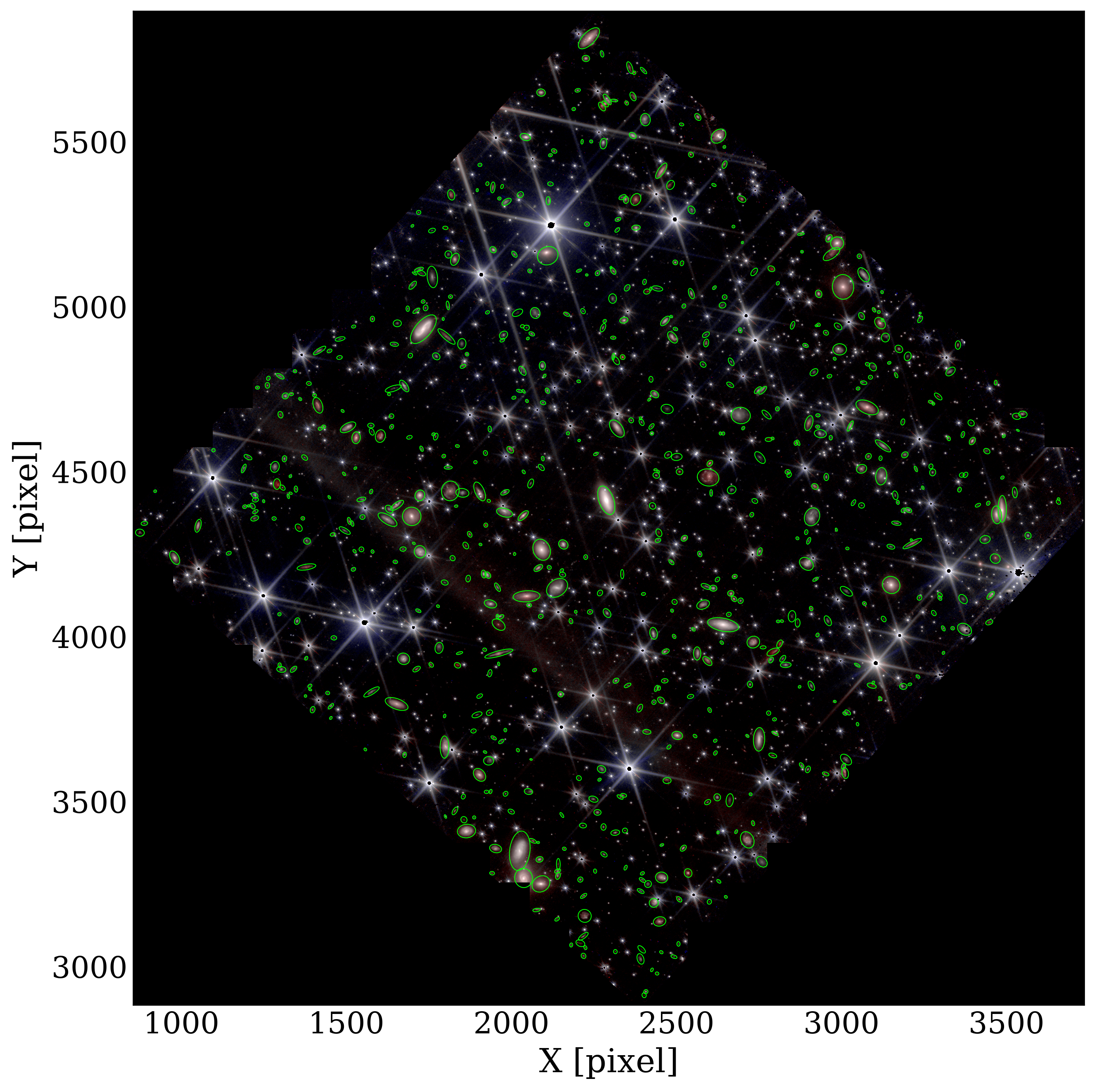}
    \caption{False-colour RGB composite image of the NIRISS field for NGC\,2808, obtained by combining the F200W (red in RGB composition) and F155W (blue in RGB composition) filters. The green ellipses indicate the Kron apertures utilised by \texttt{SExtractor} to determine the positions and fluxes of the extragalactic sources with fluxes in F200W over $5\sigma$, to avoid image overcrowding in the visualisation.}
    \label{fig:Extragal}
\end{figure}

\begin{figure}
    \centering
    \includegraphics[height=.8\linewidth]{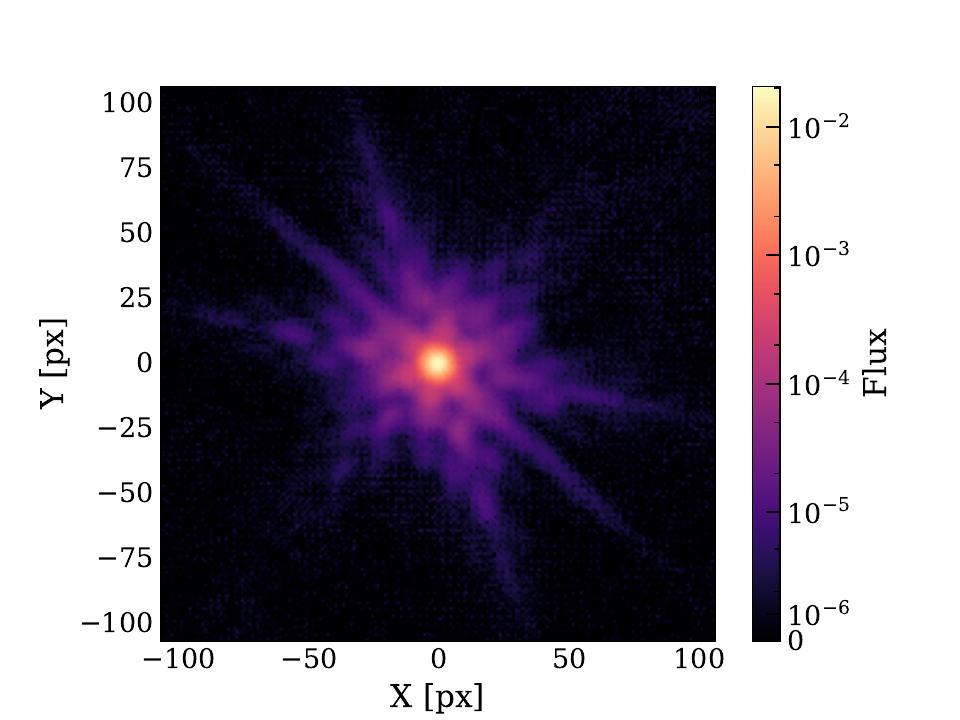}
    \caption{ePSF extracted using \texttt{EPIMETHEUS} derived using the F200W stacked image of NGC2808.}
    \label{fig:psf}
\end{figure}

The positions, photometry, and morphologies of all detected sources were evaluated using both Kron elliptical apertures (shown as green ellipses in Fig.\,\ref{fig:Extragal}) with the default parameters listed in Table \,\ref{tab:SExtr}, and ePSF fitting. The ePSF models (an example is shown in Fig. \ref{fig:psf}) 
were constructed using \texttt{EPIMETHEUS} \citep{Benotto+2026}, applying an oversampling factor of 3 and selecting only unsaturated stars fainter than $m_{\rm F200W}^{\rm Vega}=20 $ mag to avoid the detector's non-linear regime. This magnitude threshold for unsaturated stars was determined from the CMDs shown in Fig.\,\ref{fig:CMDs}. The ePSF was derived independently for both filters (F115W and F200W) and for each observed cluster field.

\renewcommand{\arraystretch}{1.3}
\begin{table}
	\centering
	\caption{\centering SExtractor configuration parameters.}
	\label{tab:SExtr}
	\begin{tabular}{lc}
		\hline
		Parameter & Value \\
		\hline
		\multicolumn{2}{c}{\textit{Detection \& Deblending}} \\
		\hline
		\texttt{DETECT\_MINAREA} & 5 \\
		\texttt{DETECT\_THRESH} & 1.5 \\
		\texttt{ANALYSIS\_THRESH} & 1.5 \\
		\texttt{THRESH\_TYPE} & Relative \\
		\texttt{FILTER\_NAME} & \texttt{gauss\_2.0\_5x5.conv} \\
		\texttt{DEBLEND\_NTHRESH} & 64 \\
		\texttt{DEBLEND\_MINCONT} & 0.0025 \\
		\texttt{CLEAN} & Y \\
		\texttt{CLEAN\_PARAM} & 1.0 \\
		\hline
		\multicolumn{2}{c}{\textit{Background Estimation}} \\
		\hline
		\texttt{BACK\_TYPE} & AUTO \\
		\texttt{BACK\_SIZE} & 32 \\
		\texttt{BACK\_FILTERSIZE} & 3 \\
		\texttt{BACKPHOTO\_TYPE} & LOCAL \\
		\texttt{BACKPHOTO\_THICK} & 24 \\
		\hline
		\multicolumn{2}{c}{\textit{Photometry \& PSF}} \\
		\hline
		\texttt{PHOT\_APERTURES} & 4, 8 \\
		\texttt{PHOT\_AUTOPARAMS} & 2.5, 3.5 \\
		\texttt{PHOT\_AUTOAPERS} & 2.0, 0.0 \\
		\texttt{PHOT\_FLUXFRAC} & 0.5 \\
		\texttt{PSF\_NMAX} & 1 \\
		\hline
	\end{tabular}
\end{table}

\begin{figure*}
    \centering \includegraphics[height=0.45\linewidth]{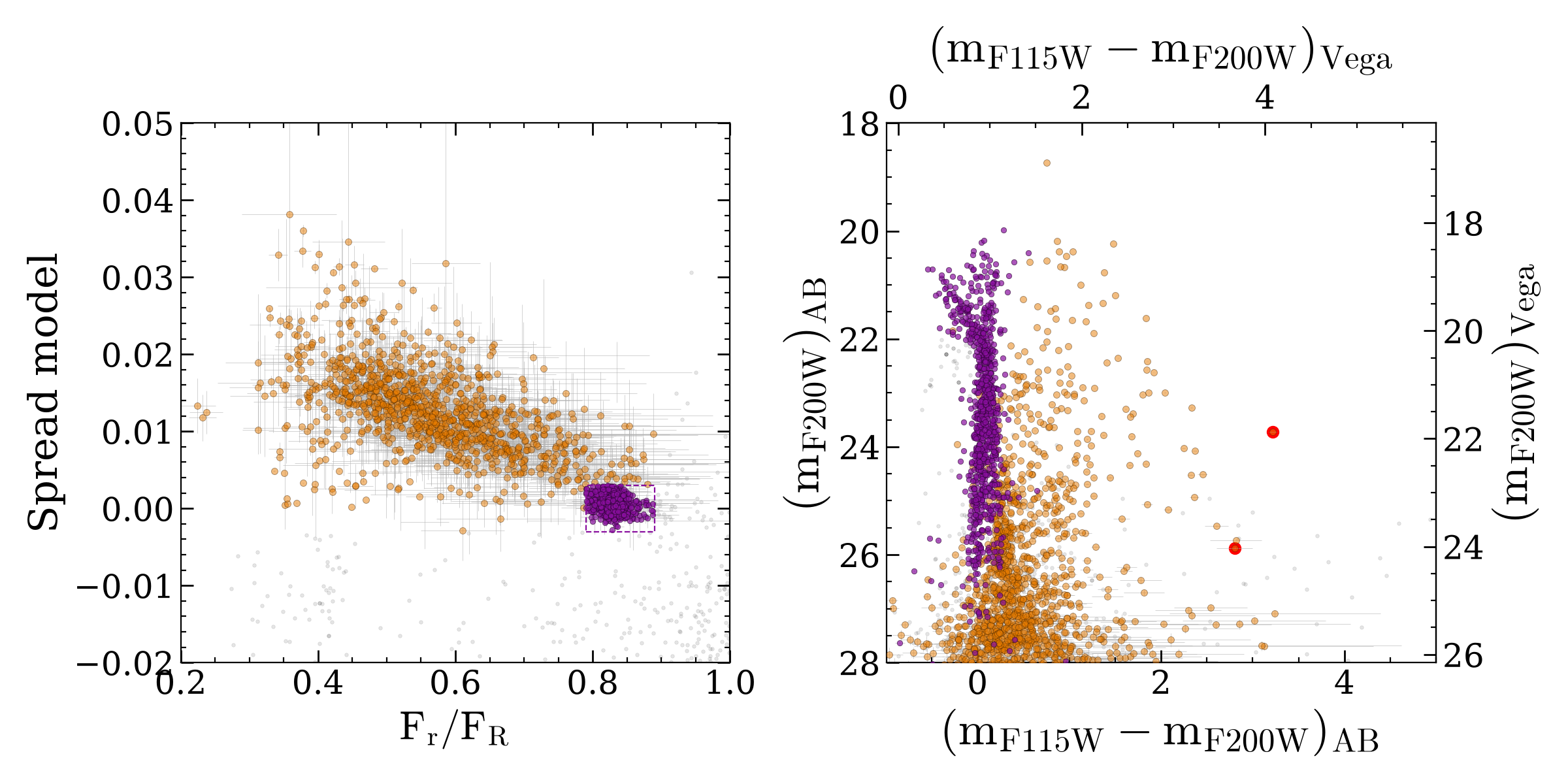}
    \caption{\emph{Left panel:} Diagnostic diagram for the NGC\,2808 observed field, showing the \texttt{SExtractor} \texttt{SPREAD\_MODEL} parameter as a function of the flux ratio $F_r / F_R$, measured within circular apertures of radii $r = 2$ and $R = 4$ pixels on the F200W stacked image. Purple points indicate point-like sources, grey points represent artefacts, and orange points denote extended sources. \emph{Right panel:} CMD of NGC\,2808, where colours and magnitudes (extracted within an aperture of 4 pixels) along the vertical axis are expressed in the AB and Vega photometric systems. The plot illustrates the contamination from extended sources, whereas data points marked with red circles correspond to the dropout galaxies shown in Fig.\,\ref{fig:galaxy1}.}
    \label{fig:sieve}
\end{figure*}

To separate point-like from extended sources, we constructed the diagnostic diagram shown in the left panel of Fig.\,\ref{fig:sieve}, which plots the \texttt{SExtractor} \texttt{SPREAD\_MODEL} parameter against the flux ratio $F_r/F_R$ measured within circular apertures of radii $r=2$ and $R=4$ pixels on the F200W stacked image. Point-like sources (shown in purple in Fig.\,\ref{fig:sieve}) cluster tightly within a locus centred at $F_r/F_R \approx 0.84$ and $\texttt{SPREAD\_MODEL} \approx 0$. Objects with $F_r/F_R$ approaching one correspond to image artefacts (grey points in Fig.\,\ref{fig:sieve}), whereas extended sources form a broader diffuse distribution (orange points in Fig.\,\ref{fig:sieve}).

However, the extended-source locus suffered from residual contamination caused by prominent diffraction spikes of saturated stars, which \texttt{SExtractor} frequently misidentified as extragalactic objects. 
To overcome this challenge, we generated custom masks for every point-like source and saturated star (identified by central NaN values) within the observed regions.
Using the ePSF-fitted centroids of point-like sources as reference points, each mask was designed to encompass all contiguous pixels with intensities exceeding $5\sigma$ above the local background. To prevent background galaxies blended with the diffraction spikes from being inadvertently masked, we enforced a 180-degree rotational symmetry on each stellar mask. 

Subsequently, we cross-matched the Kron apertures against these stellar masks. Any detection with more than 50\% of its Kron aperture area falling within a masked region was flagged. If its \texttt{SPREAD\_MODEL} placed it inside the point-like locus, the object was retained as a star. Otherwise, it was classified as a diffraction artefact and rejected. Finally, we performed a visual inspection of the preliminary extragalactic catalogue to correct any remaining detections that wrongly passed the automated criteria.

Through this procedure, we identified 1733 extragalactic candidates in NGC\,288, 1463 in NGC\,1851, and 1291 in NGC\,2808. Instrumental magnitudes were measured within Kron apertures for extended sources and via ePSF fitting for point-like sources across both the F115W and F200W filters. Note that our point-like catalogue includes all unresolved detections without applying decontamination cuts for Galactic field stars or compact extragalactic sources, such as Active Galactic Nuclei (AGNs) or Little Red Dots (LRDs).

The final catalogues presented in this work provide the pixel centroid coordinates $\rm (X, Y)$, calibrated AB magnitudes ($m_{\rm F115W}$ and $m_{\rm F200W}$) derived from Kron apertures for extended objects and ePSF fitting for point-like sources, as well as the $m_{\rm F115W} - m_{\rm F200W}$ colour index. Instrumental magnitudes were converted into the AB system by applying the standard photometric zero-points referenced to a flux density of 3631 Jy. Additionally, to obtain magnitudes in the Vega photometric system (shown in the right panel of Fig.\,\ref{fig:sieve}), zero-points were derived by cross-calibrating the unflagged \texttt{SExtractor} detections with the calibrated \texttt{KS2} stellar catalogue. The final zero-point for each filter was computed as the median of the magnitude differences between the two catalogues. 

\subsection{F115W-Dropout Galaxies}
\begin{figure*}
    \centering
    \includegraphics[height=.3\linewidth]{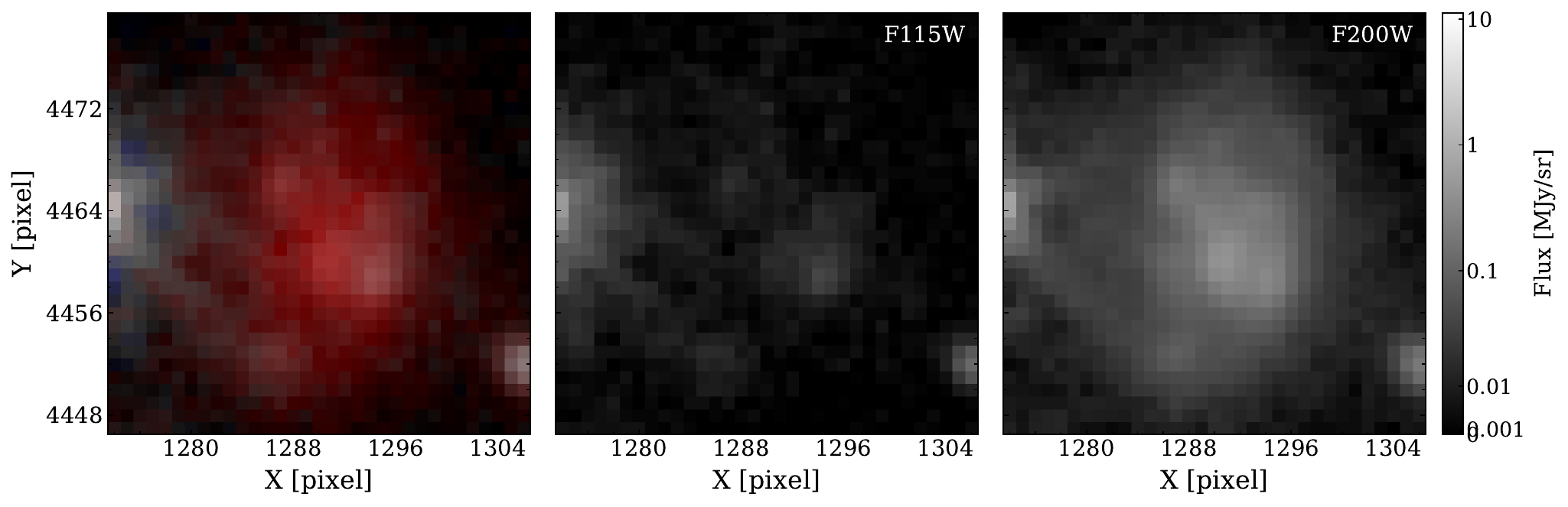}
    \includegraphics[height=.3\linewidth]{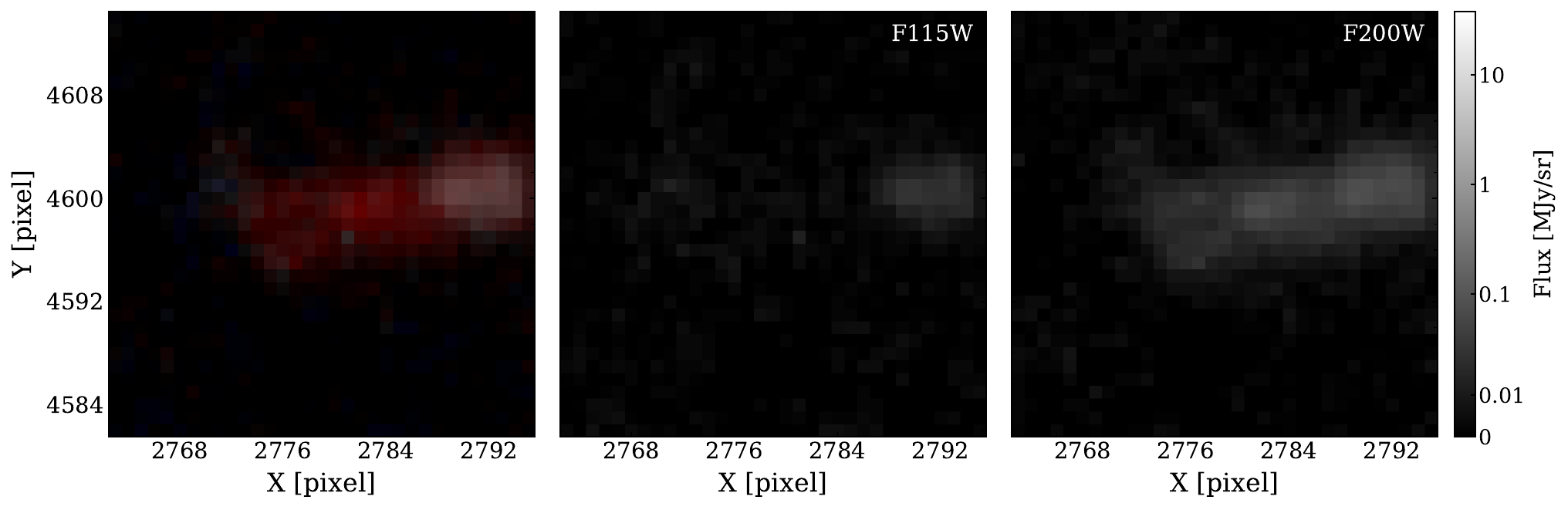}
    \caption{Cutouts of candidates identified as F115W-dropout galaxies in the background of the observed field of NGC\,2808 (RA = 09:10:33.2, DEC = -64:55:05 for the upper panels, RA = 09:10:48.4, DEC = -64:54:56 for the lower panels). \emph{Left panel}: RGB composite cutout centred on the source, highlighting its extremely red colour. \emph{Middle panel}: Cutout in the F115W filter, where the source is undetected. \emph{Right panel}: Clear detection of the same source in the F200W filter. The colorbar indicates the surface brightness in units of MJy/sr.}
    \label{fig:galaxy1}
\end{figure*}

An analysis of the calibrated $m_{\rm F115W} - m_{\rm F200W}$ colours reveals a subset of intriguing objects that are robustly detected in the F200W band but remain completely undetected (below the $3\sigma$ threshold) in the F115W filter. These sources are classified as F115W-dropout galaxies (representative examples are shown in Fig.\,\ref{fig:galaxy1}). 

They could potentially represent high-redshift galaxies, where the Lyman break suppresses the flux in the bluer band, or heavily dust-obscured galaxies, where severe reddening renders them visible only at longer wavelengths. Future follow-up multi-band photometry or spectroscopy will be useful to break this intrinsic redshift-dust degeneracy.

\section{Insights on the Jao Gap of $\omega$\,Centauri} \label{app:MdwarfGap}

\begin{figure*}
    \centering
    \includegraphics[height=.58\linewidth]{wCen_Hess_JaoGap.pdf}
    \includegraphics[height=.58\linewidth]{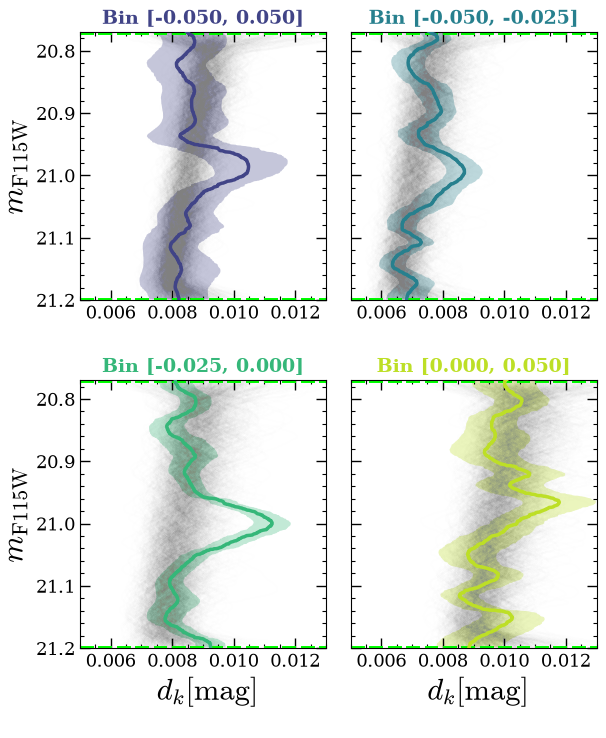}
    \caption{
    \emph{Left panel}: Reproduction of the 2D Hess map of the verticalised MS plotted in Figure\,\ref{fig:wCenNIRISS}. The lime dashed box encloses the region named Jao Window. See text for details.
    \emph{Right panel}: 
    Multi-scale $k$NN weighted distance profiles ($d_k$) extracted within each of the vertical slices (indicated in the panel headers). In each subplot, the grey lines in the background represent the simulated profiles without the Jao gap, while the thick coloured curves illustrate the final multi-scale kNN profile after the Gaussian smoothing. The shaded areas show the $\pm1\sigma$ statistical uncertainty.}
    \label{fig:wCenNIRISSapp}
\end{figure*}

To investigate the Jao Gap of $\omega$\,Centauri detected in Section\,\ref{subsec:wCen} in greater detail and quantify variations in the stellar density across the CMD of Figure\, \ref{fig:wCenNIRISSapp}, we developed a multi-step procedure based on a modified version of the $k$-nearest neighbours ($k$NN) approach \citep{cover1967a}. We first selected the region of the verticalized CMD encompassing the discontinuity, delimited by the green dashed rectangle in Figure\,\ref{fig:wCenNIRISS} (hereafter, the `Jao window'). We then generated $N_{\rm r}=1000$ uniformly distributed random test points.

The use of randomly distributed test points is a key ingredient of our approach and distinguishes it from the classical $k$NN method, in which distances are evaluated at the positions of the observed stars themselves. This distinction is particularly important when investigating underdense features such as the Jao gap. Indeed, a star located along the border of the Jao gap experiences a highly asymmetric local distribution, with an underdense region on one side and a high-density zone on the other. Since relatively few stars populate the gap, the classical approach inevitably draws the closest neighbours from the high-density region alone, overlooking the underdense feature. By contrast, randomly distributed test points sample the entire CMD region independently of the positions of the observed stars, including the underpopulated magnitude range corresponding to the gap. Test points falling within this region have relatively few nearby stars and therefore larger $k$NN distances, allowing the density minimum to be identified more clearly.

For each test point, we calculated the median Euclidean distance, $d_{\rm k}$, to its $k$ nearest observed stars, using both the magnitude and $\Delta {\rm Colour}$ coordinates. The associated uncertainty for each $d_{\rm k}$ point was estimated as the rolling standard deviation over a window of size k, with the corresponding weights defined as the inverse variance.  

The underlying principle is that the distance to the $k$NN is inversely related to the local stellar density: large values of $d_{\rm k}$ therefore correspond to regions of low density, whereas small values indicate densely populated regions. A stellar-density minimum, such as the Jao gap, consequently manifests itself as a localised enhancement in the distribution of $k$NN distances.

To ensure that our detection is not dependent on an arbitrary choice of spatial scale, we adopted a multi-$k$ approach, computing the distances for $k=20$, 30, and 40. Subsequently, we combined the $d_{\rm k = [20, 30,40]}$ measurements through an inverse-variance-weighted average and applied a Gaussian filter to the combined profile with $\sigma=N_{\rm r}/30$ to obtain the smoothed coloured trend shown in Figure\,\ref{fig:wCenNIRISSapp}.

This method confirms the sudden stellar-density variation at $m_{\rm F115W}\sim20.98$ mag, previously identified by eye and associated with the Jao gap. 

To assess its statistical significance, we performed Monte Carlo simulations. Starting from the observed LF derived from the CMD, we masked the magnitude interval corresponding to the `Jao window’ and reconstructed the underlying trend by linearly interpolating between the regions immediately above and below the gap. Using this gap-free LF, we generated synthetic CMDs containing the same total number of stars as the observed sample. The magnitudes of the synthetic stars were drawn from the interpolated LF, while their colours were empirically resampled directly from the observed CMD distribution at the corresponding magnitude, without assuming any parametric distribution. We then applied the same multi-step modified $k$NN approach to each synthetic CMD and measured the residual area between the observed Jao gap and the gap-free simulation. 

We quantified the detection significance by fitting a Gaussian to the distribution of residuals obtained from all simulations and measuring the observed offset from zero in units of the fitted standard deviation. The resulting significance is $3.9\,\sigma$, supporting the detection of the Jao gap.

We further consider the three vertical bins enclosed by the dotted lines in Fig.\,\ref{fig:wCenNIRISSapp} and 
applied the same procedure to investigate possible variations in the gap position across different stellar populations. Since the colour spread below the MS knee is primarily driven by variations in oxygen abundance, the blue, middle, and red bins are predominantly populated by O-rich, O-intermediate, and O-poor stars, respectively. We find that the gap occurs at $m_{\rm F115W}\sim21.00$ in the first two bins, while it is $\sim0.03$ mag brighter among O-poor stars, thus confirming previous visual detections. The corresponding detection significances are $2.0\,\sigma$, $5.4\,\sigma$, and $2.1\,\sigma$ for the bluer, middle, and redder bins, respectively.

%%%%%%%%%%%%%%%%%%%%%%%%%%%%%%%%%%%%%%%%%%%%%%%%%%

% Don't change these lines
\bsp	% typesetting comment
\label{lastpage}
\end{document}